\documentclass[reprint,superscriptaddress,amsmath,amssymb,aps,floatfix]{revtex4-2}

\usepackage[utf8]{inputenc}
\usepackage[english]{babel}
\usepackage{graphicx}
\usepackage{array}
\usepackage{braket}
\usepackage{physics}
\usepackage{amsthm}
\usepackage{mathtools}
\usepackage{enumitem}
\usepackage{placeins}
\usepackage[scale=0.90]{tgheros}
\usepackage{xcolor}
\usepackage{quantikz}
\usepackage{hyperref}
\hypersetup{colorlinks=true,linkcolor=blue!60!black,citecolor=blue!60!black,urlcolor=blue!60!black}

\newtheorem{smlemma}{Lemma}

\renewcommand{\exp}[1]{\text{exp}\left( #1 \right)}
\newcommand{\sm}{Supplemental Material}
\newcommand{\Ftwo}{\mathbb{F}_2}
\newcommand{\code}[1]{\texorpdfstring{$[\![#1]\!]$}{[[#1]]}}
\newcommand{\pfa}{PFA}
\newcommand{\dec}{Tiered-BP+PFA}

\begin{document}

\title{Decoding high-rate quantum LDPC codes by Pauli-frame adjudication}

\author{Yuguo Shao}
\affiliation{Yau Mathematical Sciences Center, Tsinghua University, Beijing 100084, China}
\affiliation{Beijing Institute of Mathematical Sciences and Applications, Beijing 100407, China}

\author{Zimu Li}
\affiliation{Yau Mathematical Sciences Center, Tsinghua University, Beijing 100084, China}

\author{Zhengyi Han}
\affiliation{Yau Mathematical Sciences Center, Tsinghua University, Beijing 100084, China}

\author{Zi-Wen Liu}
\email{zwliu0@tsinghua.edu.cn}
\affiliation{Yau Mathematical Sciences Center, Tsinghua University, Beijing 100084, China}

\begin{abstract}
Quantum low-density parity-check (qLDPC) codes promise scalable, low-overhead quantum memories, yet fast and accurate decoding remains a key bottleneck. In multi-round decoding, a significant source of logical errors is the difficulty of identifying the correct logical class among available candidates.
Here we introduce Pauli-frame adjudication, a general spacetime scheme for boosting decoding accuracy under circuit-level noise.
Rather than requiring a more accurate underlying decoder, it refines candidate error configurations in the Pauli frame, both within and across logical classes, before comparing their costs.
Combined with lightweight tiered belief propagation (BP), it yields a single training-free decoder that lowers the circuit-level logical error rate on the bivariate bicycle \code{144,12,12} code by up to $40\times$ relative to Relay-BP, reaching $8.7\times10^{-10}$ per cycle at $p=0.1\%$ (0.76~ms one-shot).
For recent ultrahigh-rate codes, this decoder reaches $7.9\times10^{-10}$ per cycle on the Mitten \code{300,60,14} code ($p=0.2\%$, 3.6~ms one-shot), a factor of $39$ below the rate reported for the telescoping decoder with integer programming, and $1.0\times10^{-10}$ logical errors per logical qubit per round on the Kasai \code{1152,580} code under phenomenological noise ($p=1.5\%$, 0.73~ms one-shot), below the recently reported neural triage rate.
\end{abstract}

\maketitle

\section{introduction}
Quantum low-density parity-check (qLDPC) codes achieve high encoding rates with bounded-weight parity checks~\cite{tillich2014quantum,panteleev2022asymptotically}, providing a foundation for fault-tolerant quantum computation with asymptotically constant space overhead~\cite{gottesman2014fault}.
The drive to reduce qubit overhead has spurred intense interest in high-rate qLDPC codes, exemplified by bivariate bicycle codes~\cite{bravyi2024high}.
Recent finite-length constructions motivated by reconfigurable atom arrays~\cite{bluvstein2024logical,xu2024constant} push encoding rates even higher, from $1/5$ for lifted-product Mitten codes~\cite{bhardwaj2026high} to $1/2$ and above for Kasai's affine-permutation and related families~\cite{kasai2026breaking,zhao2026towards,yang2026designer,lu2026quantum,lee2026design}.
Decoding these codes with both high accuracy and low latency is crucial yet particularly challenging, as quantum degeneracy and short cycles in large spacetime decoding graphs often leave standard belief propagation (BP) unconverged or converged to the wrong logical class~\cite{poulin2008iterative,raveendran2021trapping,chytas2026temporal}.
BP-based decoders add post-processing~\cite{panteleev2021degenerate,roffe2020decoding,hillmann2024localized,wolanski2024ambiguity}, notably ordered-statistics (BP+OSD) and localized-statistics (BP+LSD) decoding, or modify message passing, as in Relay-BP~\cite{muller2025improved} and related schemes~\cite{maan2025decoding,koutsioumpas2025automorphism,ye2026priortilt,cai2026dithered}.
Other designs turn to graph and beam search~\cite{beni2025tesseract,ye2025beam}, tiered cascades escalating to integer programming~\cite{bhardwaj2026high,zhao2026towards}, or neural networks~\cite{hu2026fast,gu2026scalable,bilgin2026distilling}.
Much of this effort has focused on improving the underlying decoder to directly generate a more accurate correction, typically leaving the choice among raw candidates to simple rules.

Here we pursue a complementary route to better decoding performance by separating candidate generation from deciding which logical class to return.
Simple selection rules, such as accepting the first converged candidate~\cite{ye2026priortilt,wang2026fully} or ranking candidates by their raw costs~\cite{muller2025improved,koutsioumpas2025automorphism,cai2026dithered}, can fail even when the correct logical class is already represented. In particular, superfluous or mistimed errors can inflate a candidate's cost without changing its logical class, distorting the comparison between competing classes. Moreover, when the correct logical class is absent from the initial candidate set, selection alone cannot recover it.

\begin{figure*}[t]
\centering
\includegraphics{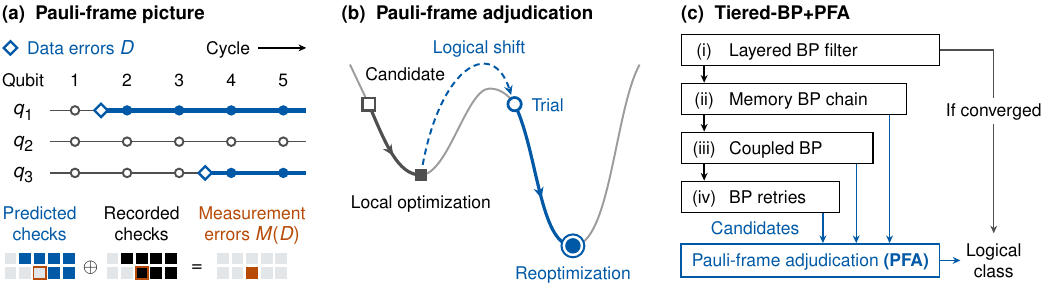}
\caption{\textbf{Pauli-frame adjudication (PFA) with tiered belief propagation (BP).}
(a)~Pauli-frame picture illustrated on a three-qubit repetition code.
A proposed data-error set $D$ (diamonds) sets the Pauli frame (filled circles mark flipped bits) and predicted check outcomes (blue).
Their bitwise difference from the recorded check outcomes (black) uniquely fixes the measurement errors $M(D)$ (orange), leaving only the final-readout constraint $H_Z f_R(D)=H_Z z$.
The top and bottom rows of each grid check $(q_1,q_2)$ and $(q_2,q_3)$, respectively.
(b)~Pauli-frame adjudication refines each candidate in two steps.
Starting from the candidate in (a) (open square), local optimization descends to a lower-cost configuration within the same logical class (filled square).
A logical shift (dashed arrow) then produces a trial configuration (open circle) in a competing class, and reoptimization finds its lower-cost representative (ring); the lowest-cost configuration determines the returned logical class.
(c)~\dec{} pairs a four-stage BP cascade with PFA.
Stage~(i) returns the logical class directly if BP converges; otherwise, stages~(ii)--(iv) supply candidates to PFA as needed.
If the lowest-cost candidate after PFA refinement comes from the fallback stage~(iv), a final coupled search (not shown in the diagram) supplies additional candidates for re-adjudication.}
\label{fig:concept}
\end{figure*}

We show how a spacetime perspective on fault tolerance~\cite{dennis2002topological,delfosse2023spacetime,hillmann2025fault,pesah2025fault,xu2026theory} leads to a general approach to multi-round decoding that addresses these limitations.
For a given detector record, a candidate's logical class depends only on its final Pauli frame modulo stabilizers, whereas its cost depends on the full error history.
Lowering this cost directly on the decoding graph is challenging because each update must satisfy all detector constraints.
In the Pauli-frame picture~\cite{knill2005quantum,terhal2015quantum} [Fig.~\ref{fig:concept}(a)], however, any set of data errors together with the recorded check outcomes uniquely determines all check-measurement errors, leaving only the final-readout constraint.
This decoupling enables direct optimization over data errors alone, refining each candidate within its logical class and probing competing classes via low-weight shifts.
We term this scheme Pauli-frame adjudication (\pfa), in which the lowest-cost refined configuration determines the returned logical class [Fig.~\ref{fig:concept}(b)].

Pairing \pfa{} with a lightweight tiered BP cascade yields a single training-free decoder, \dec{} [Fig.~\ref{fig:concept}(c)], that combines high accuracy with fast decoding across prominent high-rate qLDPC code families.
In circuit-level simulations of the Bivariate Bicycle (BB) \code{144,12,12} code, \dec{} achieves the lowest estimated block logical error rate per cycle among eight decoders across $p\in[0.1\%,0.6\%]$, reaching $8.69\times10^{-10}$ at $p=0.1\%$---$3.2\times$ below joint Relay-BP, $7.7\times$ below PriorTilt, $39.9\times$ below separate-sector Relay-BP, and more than three orders of magnitude below BP+LSD-0.
On the Mitten \code{300,60,14} code at $p=0.2\%$, \dec{} achieves $7.94\times10^{-10}$ per cycle even without integer programming, a factor of $38.7$ below the rate reported for the full telescoping decoder~\cite{bhardwaj2026high}.
On the Kasai \code{1152,580,\le12} code under phenomenological noise at $p=1.5\%$, \dec{} requires no training yet achieves $1.04\times10^{-10}$ logical errors per logical qubit per round, comparable to the $1.84\times10^{-10}$ reported for the neural triage decoder trained specifically for this code~\cite{hu2026fast}.
At these three benchmark points, \dec{} achieves millisecond-scale one-shot latency on a single GPU, averaging 0.76, 3.60, and 0.73~ms, respectively.
To illustrate the contribution of adjudication, we compare decision rules on identical candidate sets from the tiered BP cascade for the smaller Mitten \code{150,30,10} code at $p=0.2\%$.
Relative to accepting the first converged candidate, the reduction in failures rises from $36.0\%$ with raw-cost ranking to $60.4\%$ with \pfa{} and further to $65.9\%$ with additional candidates from a final coupled BP search.

\section{Pauli-frame adjudication}

Here we consider a $Z$-basis memory experiment on an $n$-qubit CSS code (the $X$-basis case follows by interchanging $X$ and $Z$).
We perform $R$ syndrome extraction cycles followed by a final readout of all data qubits.
Let $H_Z\in\Ftwo^{m\times n}$ be the parity-check matrix for the $m$ $Z$-type checks.
The experiment records the outcome $s_{h,t}\in\Ftwo$ of check $h$ in cycle $t$ and the final readout $z\in\Ftwo^{n}$.

Within each cycle, independent Pauli errors on gates, ancilla resets, measurements, and idles propagate through the Clifford extraction circuit. These errors give rise to two types of mechanisms: data errors $(\delta,t)$ that apply a single-qubit flip or multi-qubit hook error $v_\delta\in\Ftwo^{n}$ in cycle $t$, and check-measurement errors $(h,t)$ that flip only $s_{h,t}$.
After merging errors with identical effects, each independent data error occurs with probability $p^{\mathrm{d}}_{\delta,t}$
and carries log-likelihood-ratio weight $w^{\mathrm{d}}_{\delta,t}=\ln[(1-p^{\mathrm{d}}_{\delta,t})/p^{\mathrm{d}}_{\delta,t}]$, with analogous probabilities $p^{\mathrm{m}}_{h,t}$ and weights $w^{\mathrm{m}}_{h,t}$ for measurement errors.
The cost of an error configuration is the sum of its error weights and equals its negative log-probability up to a constant. Finding the most likely error configuration consistent with the recorded outcomes therefore reduces to minimizing this cost
(details in \sm{}, Sec.~\ref{sm:frame}).

Conventionally, this minimization is performed on the spacetime decoding graph: detectors compare consecutive check outcomes $s_{h,t}$ and connect to the errors that flip them. Given a candidate error configuration, updating it directly on this graph to lower its cost is difficult because every update must satisfy all detectors. By switching to the Pauli-frame picture [Fig.~\ref{fig:concept}(a)], \pfa{} eliminates the detector constraints, since data errors alone determine all check-measurement errors.

In this picture, the $X$-type Pauli frame is the cumulative bit-flip vector in $\Ftwo^{n}$ tracked across the $n$ data qubits. Starting from $f_0(D)=0$, a data-error set $D$ of pairs $(\delta,t)$ updates the post-cycle frame at each cycle $t\in\{1,\dots,R\}$ via $f_t(D)=f_{t-1}(D)\oplus\bigoplus_{\delta:\,(\delta,t)\in D}v_\delta$, where $\oplus$ is the $\mathbb{F}_2$ addition. For each check $h$ in cycle $t$, the incoming frame $f_{t-1}(D)$ and the cycle-$t$ data errors in $D$ determine its noiseless outcome $\hat s_{h,t}(D)\in\Ftwo$. Comparing $\hat s_{h,t}(D)$ against the recorded outcome $s_{h,t}$ uniquely reconstructs the measurement-error set as $M(D)=\{(h,t):\hat s_{h,t}(D)\neq s_{h,t}\}$. Because $(D,M(D))$ reproduces all check outcomes for any $D$, the only constraint on $D$ comes from the final readout $z$, namely $H_Z f_R(D)=H_Z z$.
Even an unconverged decoder output can therefore be completed into a valid candidate by pairing its data errors $D$ with $M(D)$ and resolving the final-readout mismatch $H_Z(z\oplus f_R(D))$ via ordered-statistics decoding on $H_Z$~\cite{shao2026bppfc}.
Every valid configuration $(D,M(D))$ has cost
\begin{equation}
c(D)=\sum_{(\delta,t)\in D} w^{\mathrm{d}}_{\delta,t}+\sum_{(h,t)\in M(D)} w^{\mathrm{m}}_{h,t}.
\label{eq:cost}
\end{equation}

Two valid configurations $D$ and $D'$ reproduce the same detector record, so their full error histories differ by a spacetime cocycle~\cite{hillmann2025fault,pesah2025fault,xu2026theory}.
As shown in Sec.~\ref{sm:frame-cochain}, the final Pauli frame identifies the cohomology class of this cocycle with $[L]\in\ker H_Z/\mathcal{S}_X$, where $L=f_R(D')\oplus f_R(D)$ and $\mathcal{S}_X\subseteq\ker H_Z$ is the $X$-type stabilizer subspace.
Thus $D$ and $D'$ lie in the same logical class if and only if $L\in\mathcal{S}_X$.
Because $c(D)$ depends on the full error history rather than the final frame alone, configurations in the same logical class can have very different costs.
Raw candidates from a decoder or sampler rarely minimize $c(D)$ within their class. Even when multiple candidates are generated, the initial set may miss the true logical class altogether.
Rather than ranking raw candidates directly, \pfa{} refines each in two steps before comparing costs [Fig.~\ref{fig:concept}(b)]: local optimization within its logical class, followed by stabilizer and logical shifts. Proofs, the full spacetime cochain formulation, and implementation details are given in the \sm{} (Secs.~\ref{sm:frame} and \ref{sm:stages}).

\emph{Local optimization within a logical class.} To lower $c(D)$ within a candidate's class, we alternate exact updates on individual qubits with local replacements of hook errors. For each data qubit~$i$, let $D_i\subseteq D$ be the set of single-qubit errors on $i$ over all $R$ cycles.
We update $D$ to $D'=(D\setminus D_i)\cup D'_i$ by choosing $D'_i$ to minimize $c(D')$ while preserving its final frame bit $f_R(D')_i=f_R(D)_i$.
This optimizes the timing and multiplicity of single-qubit errors on qubit~$i$ and reduces to a shortest-path problem solved exactly by dynamic programming~\cite{viterbi1967error,forney1973viterbi}. For example, moving the error on $q_3$ in Fig.~\ref{fig:concept}(a) from cycle 4 to cycle 3 eliminates the inferred measurement error without changing the final frame. To optimize multi-qubit hook errors as well, we apply updates $D\mapsto D\mathbin{\triangle}E$ that lower $c(D)$ by interconverting hook and single-qubit errors within the same logical class ($\bigoplus_{(\delta,t)\in E}v_\delta\in\mathcal{S}_X$).

\emph{Stabilizer and logical shifts.}
To escape local minima and explore competing logical classes, we shift the final frame as $f_R(D)\mapsto f_R(D)\oplus L$, choosing $L\in\ker H_Z$ from a precomputed dictionary of low-weight $X$-type stabilizers and nontrivial logical operators.
Since $H_ZL=0$, the final syndrome is unchanged. The logical class changes if and only if $L\notin\mathcal{S}_X$.
We implement the shift via $D\mapsto D\mathbin{\triangle}E_L$, where $E_L$ contains one single-qubit error on each qubit in $\operatorname{supp}L$ at a time chosen separately for that qubit.
For a given $L$, all such updates to the full error history represent the same spacetime cohomology class, corresponding to $[L]\in\ker H_Z/\mathcal{S}_X$ (see Sec.~\mbox{\ref{sm:frame-cochain}} for details).
Different timings can nevertheless lead to different inferred measurement errors $M(D\mathbin{\triangle}E_L)$ and hence different costs.

We first rank candidate operators~$L$ by approximating $\min_{E_L} c(D\mathbin{\triangle}E_L)$ over these timings via coordinate descent~\cite{wright2015coordinate}. Because $D\mathbin{\triangle}E_L$ is generally not locally optimal, we then apply local optimization to the most promising shifts, yielding a refined configuration~$D'$ for each. Whenever the lowest-cost $D'$ satisfies $c(D')<c(D)$, we update~$D$ to $D'$ and repeat the search.
Once every candidate for a shot has been refined by local optimization and shift search, the lowest-cost configuration determines the returned logical class.

\section{The \dec{} decoder}
Because \pfa{} handles the final decision among candidates, the front-end decoder only needs to resolve easy shots quickly and supply diverse candidates on the hard tail.
We therefore pair \pfa{} with a lightweight, training-free four-stage BP cascade to form \dec{} [Fig.~\ref{fig:concept}(c); algorithmic details in Sec.~\ref{sm:stages}].

Before stage~(i), a fast BP pass on the $X$-check decoding graph captures cross-basis correlations~\cite{delfosse2014correlations,zhang2026correlated}, using its posterior marginals to update the per-shot weights $(w^{\mathrm{d}}_{\delta,t},w^{\mathrm{m}}_{h,t})$ used in both candidate generation and the adjudication cost in Eq.~\eqref{eq:cost}. With these updated weights, each shot steps through up to four stages until enough candidates are collected:

(i)~Layered BP acts as a fast filter, directly accepting converged outputs on easy shots without adjudication. (ii)~A sequential chain of disordered-memory BP runs~\cite{muller2025improved} generates multiple single-basis candidates. (iii)~Coupled two-basis BP exchanges messages across shared error events (analogous to quaternary BP~\cite{kuo2022exploiting} and graph rewiring~\cite{maan2025decoding}), with perturbed-prior retries if needed. (iv)~Single-basis BP ensembles with rescaled and perturbed priors~\cite{bhardwaj2026high,ye2026priortilt,cai2026dithered} seek additional candidates, backed by boundary completions and a BP+OSD-CS solution~\cite{roffe2020decoding} if none converge.

Whenever a shot's lowest-cost \pfa{}-refined candidate comes from these stage-(iv) prior sweeps or fallback completions, a final coupled search re-runs coupled two-basis BP and submits the resulting \pfa{}-refined candidates to the cost comparison.

\section{Benchmarks}
We study three representative codes.
For the bivariate bicycle (BB) \code{144,12,12} code~\cite{bravyi2024high}, we simulate 12 noisy cycles of its eight-step extraction circuit with ideal initial encoding and exact final syndrome, under circuit-level noise of strength $p$ (depolarizing CNOTs and idles, and ancilla reset/measurement flips), counting any error among the 24 logical observables as a block failure, reported per cycle following Ref.~\cite{bravyi2024high}.
For the Mitten \code{300,60,14} code~\cite{bhardwaj2026high}, we simulate $R=14$ cycles of its hook-free circuit with depolarizing CNOTs, ancilla resets and measurements, and pre-readout data qubits of strength $p$ (ideal data preparation, no idle noise), reported per cycle from the mean of the separate single-basis $X$- and $Z$-memory block failure probabilities~\cite{bhardwaj2026high}.
For the Kasai \code{1152,580,\le12} code~\cite{kasai2026breaking,zhao2026towards}, we use $R=8$ rounds of phenomenological noise~\cite{hu2026fast} (data depolarizing probability $p$, check-flip probability $q=4p/3$, final noiseless readout), reported per logical qubit per round~\cite{hu2026fast}.
All \dec{} one-shot latencies below are mean end-to-end wall times on a single GPU; benchmark details and extended results are given in the \sm{}.

\begin{figure*}[t]
\centering
\includegraphics[width=\textwidth]{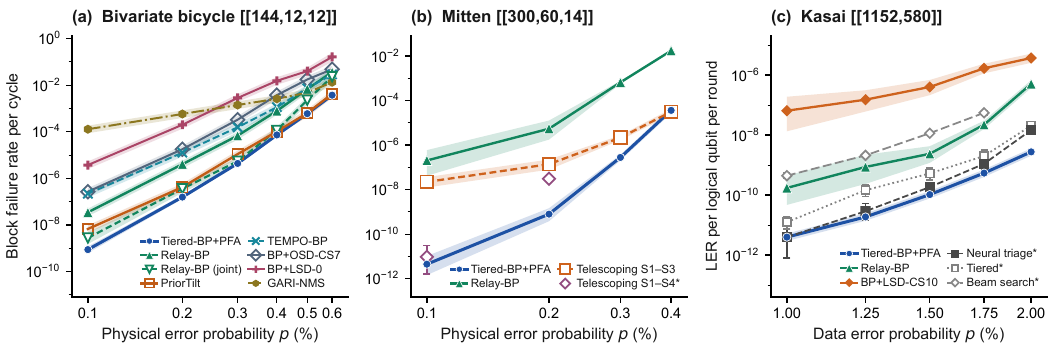}
\caption{\textbf{Logical error rates across three high-rate qLDPC code families.}
Shaded bands and error bars show 95\% Clopper--Pearson intervals (unless noted).
Panels~(a) and~(b) show the block failure rate per cycle, whereas panel~(c) shows the logical error rate (LER) per logical qubit per round.
Curves marked with~$^*$ are taken directly from published papers: Telescoping~S1--S4$^*$ from Ref.~\cite{bhardwaj2026high}, and Neural triage$^*$, Tiered$^*$, and Beam search$^*$ from Ref.~\cite{hu2026fast}.
(a)~Bivariate bicycle \code{144,12,12} under circuit-level noise ($R=12$)~\cite{bravyi2024high}.
We report $1-(1-P)^{1/12}$, where $P$ is the block failure probability across all 24 logical observables (12~$X$ and 12~$Z$).
Relay-BP uses separate $X$/$Z$ (XZ) decoding, whereas Relay-BP~(joint) uses joint (XYZ) decoding.
(b)~Mitten \code{300,60,14} under circuit-level noise ($R=14$)~\cite{bhardwaj2026high}.
We report $1-(1-\bar P)^{1/14}$, where $\bar P=(P_X+P_Z)/2$ is the mean of the separate single-basis $X$- and $Z$-memory block failure probabilities.
Error bars on Telescoping~S1--S4$^*$ show 68.27\% (rather than 95\%) intervals.
(c)~Kasai \code{1152,580}~\cite{kasai2026breaking,zhao2026towards} under phenomenological noise ($R=8$, $q=4p/3$)~\cite{hu2026fast}.
We report $[1-(1-\bar P)^{1/8}]/580$, where $\bar P=(P_X+P_Z)/2$ is the mean of the block failure probabilities of the $X$ and $Z$ sectors.
Circuit details and decoder configurations are given in the \sm{}.}
\label{fig:benchmarks}
\end{figure*}

\textit{Bivariate bicycle.}
On the BB \code{144,12,12} code, \dec{} achieves the lowest estimated block logical error rate per cycle among eight decoders at all six noise rates tested ($p\in[0.1\%,0.6\%]$) [Fig.~\ref{fig:benchmarks}(a)]. The seven baselines comprise three joint-graph decoders (PriorTilt~\cite{ye2026priortilt}, Relay-BP~(joint)~\cite{muller2025improved}, and GARI-NMS~\cite{maan2025decoding}) and four separate-sector decoders (Relay-BP~\cite{muller2025improved}, TEMPO-BP~\cite{you2026tempobp}, BP+OSD-CS7~\cite{roffe2020decoding,bravyi2024high}, and BP+LSD-0~\cite{hillmann2024localized}), and the advantage of \dec{} over nearly all of them widens markedly as $p$ decreases.
At $p=0.1\%$, \dec{} reaches a block error rate of $8.69\times10^{-10}$ per cycle (39 failures in 3.74 billion shots), which is $3.2\times$ below Relay-BP~(joint) ($2.75\times10^{-9}$), $7.7\times$ below PriorTilt ($6.70\times10^{-9}$), and $39.9\times$ below separate-sector Relay-BP ($3.47\times10^{-8}$).
At the same rate, it is more than two orders of magnitude below TEMPO-BP and BP+OSD-CS7, over three orders of magnitude below BP+LSD-0, and over five orders of magnitude below GARI-NMS.
This accuracy comes at low decoding cost: at $p=0.1\%$, \dec{} achieves 0.76~ms mean one-shot latency.
As comparisons, the two strongest baselines require 156~ms (joint Relay-BP) and 51.4~ms (PriorTilt) per shot; notably, moving Relay-BP to the joint graph incurs a $18.3\times$ latency penalty over its separate-sector counterpart (8.5~ms).

\textit{Mitten.} As shown in Fig.~\ref{fig:benchmarks}(b), we compare \dec{} on \code{300,60,14} against standard Relay-BP~\cite{muller2025improved,leverrier2026guidedfrontier} and the telescoping decoder~\cite{bhardwaj2026high}, which escalates unresolved shots through progressive BP stages (S1--S3) to integer programming (S4, Gurobi).
Across the plotted noise sweep ($p\in[0.1\%,0.4\%]$), \dec{} stays below Relay-BP throughout and, below $p=0.4\%$, opens a rapidly widening gap over both Relay-BP and S1--S3 as $p$ decreases.
At the primary point $p=0.2\%$, \dec{} achieves a block logical error rate of $7.94\times10^{-10}$ per cycle (10 failures in $9\times10^{8}$ shots; 3.60~ms mean one-shot latency), $38.7\times$ below full telescoping (S1--S4; $3.07\times10^{-8}$).
The lighter S1--S3 configuration takes 16.9~ms per shot on average (batch size~512 in S2), $4.68\times$ slower than \dec{}, and reaches a logical error rate of $1.39\times10^{-7}$ per cycle ($175\times$ higher).
\dec{} also outperforms Relay-BP ($5.45\times10^{-6}$) by more than three orders of magnitude.
At lower noise ($p=0.1\%$), \dec{} reaches $4.46\times10^{-12}$ per cycle (1.56~ms mean one-shot latency), roughly half the $9.5\times10^{-12}$ reported for full telescoping~\cite{bhardwaj2026high}, though their intervals overlap.
This is nearly $5{,}000\times$ below S1--S3 and over four orders of magnitude below Relay-BP.

\textit{Kasai.} As shown in Fig.~\ref{fig:benchmarks}(c), we compare the training-free \dec{} on \code{1152,580} against five baselines over $p\in[1\%,2\%]$: neural triage, Tiered, and beam search from Ref.~\cite{hu2026fast}, alongside Relay-BP and BP+LSD-CS10.
Neural triage pairs a per-code-trained neural message-passing network with iterative refinement and a diversification search.
Without training, \dec{} matches neural triage at $p=1\%$ ($3.96\times10^{-12}$ versus $3.95\times10^{-12}$) and achieves the lowest point estimate at all higher $p$, outperforming neural triage by $5.3\times$ at $p=2\%$ ($2.75\times10^{-9}$ versus $1.47\times10^{-8}$) and staying below Tiered ($3.2\text{--}7.8\times$), Relay-BP ($23\text{--}185\times$), beam search (over two orders of magnitude), and BP+LSD-CS10 (over three orders of magnitude) throughout.
At $p=1.5\%$, where Ref.~\cite{hu2026fast} reports neural triage's latency, \dec{} achieves 0.73~ms mean one-shot latency, compared with 4.03~ms measured for neural triage at batch size~64.
At the same rate, \dec{} achieves $1.04\times10^{-10}$ per logical qubit per round, compared with $1.84\times10^{-10}$ for neural triage, $5.26\times10^{-10}$ for Tiered, and $2.37\times10^{-9}$ for Relay-BP.

\section{Ablation study}
\begin{figure}[t]
\centering
\includegraphics[width=\columnwidth]{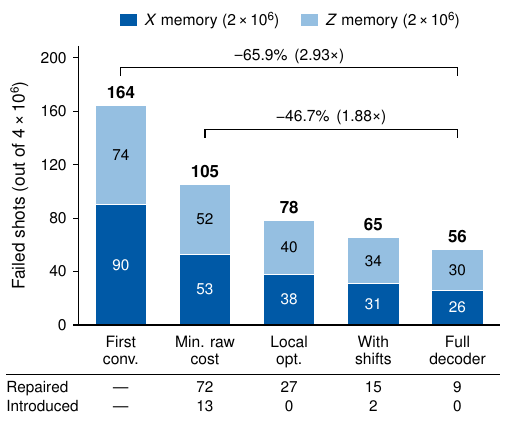}
\caption{\textbf{Ablation of Pauli-frame adjudication.}
Failed shots across $4\times10^{6}$ shots of Mitten \code{150,30,10} at $p=0.2\%$ ($R=10$).
The first four rules share identical candidate sets from stages~(i)--(iv), while the full decoder additionally includes the final coupled search.
The inset box lists failures repaired and introduced relative to the preceding rule.
The upper and lower brackets mark the failure reductions of the full decoder relative to first convergence and minimum raw cost, respectively.}
\label{fig:mechanism}
\end{figure}

To isolate the effect of each adjudication step, we consider the smaller Mitten \code{150,30,10} code ($R=10$, $p=0.2\%$), which yields sufficient failures for reliable paired comparisons.
Across $4\times10^{6}$ shots, we compare five decision rules on identical pre-search BP candidate sets.
As shown in Fig.~\ref{fig:mechanism}, relative to returning the first converged candidate (164 failures), ranking candidates by raw cost, as in Relay-BP~\cite{muller2025improved}, lowers failures to 105 (72 repaired, 13 introduced).
Ranking after within-class local optimization reduces failures to 78 (27 repaired, zero introduced).
Adding stabilizer and logical shifts lowers failures further to 65 (15 repaired, 2 introduced).
In 13 of the 15 failures repaired by shifts, all initial BP candidates belonged to the same incorrect logical class.
Only a logical shift could reach the correct class from these candidates.
Overall, \pfa{} refinement cuts failures by $38.1\%$ beyond raw-cost ranking ($105\to65$), and adding the final coupled search reaches 56 failures (9 repaired, zero introduced), a $46.7\%$ reduction below raw-cost ranking and $65.9\%$ below first convergence.
On the same 164 shots where the first converged candidate fails, warm-started integer programming (HiGHS, 300~s per shot) recovers 134 shots ($81.7\%$, with 110 proved configuration-optimal).
Thus \dec{} alone recovers $82.1\%$ ($110/134$) of the shots corrected by HiGHS within this time budget, orders of magnitude faster and without invoking an exact solver. Details are given in Sec.~\ref{sm:diagnostics}.

\section{Discussion}

We have introduced the \pfa{} framework and shown that pairing it with a lightweight BP cascade enables accurate, low-latency decoding of general qLDPC codes.
At its core, \pfa{} exploits the spacetime structure of fault tolerance to separate the logical action of a correction from the cost of realizing it.
As the Mitten ablation demonstrates, local refinement can improve the ranking of competing logical classes, while logical shifts can recover the correct class even when all initial BP candidates belong to the same incorrect class.
This separation of candidate generation from adjudication suggests a different design principle for fast iterative decoders.

The \pfa{} framework can be extended in several directions.
Because it is agnostic to the candidate source, pairing \pfa{} with alternative or hybrid front ends~\cite{muller2025improved,shutty2026efficient,beni2025tesseract,gokduman2026chromatic,hu2026fast} optimized for speed and candidate diversity offers a direct path to higher accuracy and smaller search budgets.
Accounting for quantum degeneracy could further improve adjudication and bring \pfa{} closer to maximum-likelihood decoding~\cite{pryadko2020maximum,leverrier2026approximating}.
More broadly, \pfa{} could extend beyond quantum memories to the decoding of fault-tolerant logical operations~\cite{xu2024constant,bhardwaj2026high,bluvstein2024logical,cain2024correlated,xu2026theory}.

From an experimental perspective, \dec{} is a promising candidate for near-term fault-tolerant demonstrations.
Because it requires no training, it can directly incorporate updated device error-rate estimates through its decoding weights as hardware is recalibrated.
Its millisecond-scale one-shot latency on a single GPU brings real-time decoding of high-rate qLDPC codes within reach for neutral-atom~\cite{bhardwaj2026high} and trapped-ion~\cite{brown2026kirigami} experiments.
For faster solid-state platforms, mapping its lightweight BP front end~\cite{muller2025improved,maan2025decoding} and local refinement kernels onto FPGA or ASIC hardware could push decoding down to the microsecond scale.
By elevating fast, training-free iterative decoders to high accuracy, \pfa{} opens a practical path toward scalable high-rate qLDPC memories and, ultimately, fault-tolerant quantum processors.

\textit{Data and code availability.}---The \dec{} implementation, evaluation scripts, and benchmark data are available at \url{https://github.com/yuguoshao/PFA}.

\begin{acknowledgments}
This work is supported in part by NSFC under Grant No.~12475023 and startup funding from YMSC.

\emph{Note added.} While completing this manuscript, we became aware of independent work~\cite{he2026feed} on candidate refinement for qLDPC decoding.
Their method, FEED, uses a low-temperature approximation to rank logical classes by free energy.
Our complementary approach uses the spacetime structure of fault tolerance to optimize Pauli-frame fault histories, allowing a single candidate to seed a search within and across logical classes.
\end{acknowledgments}

\bibliography{main}

\widetext
\setcounter{section}{0}
\setcounter{secnumdepth}{3}
\renewcommand{\thesection}{S\arabic{section}}
\renewcommand{\theequation}{S\arabic{equation}}
\renewcommand{\thetable}{S\arabic{table}}
\renewcommand{\thefigure}{S\arabic{figure}}
\renewcommand{\theHequation}{S\arabic{equation}}
\renewcommand{\theHfigure}{S\arabic{figure}}
\renewcommand{\theHtable}{S\arabic{table}}
\setcounter{equation}{0}
\setcounter{table}{0}
\setcounter{figure}{0}
\begin{center}
\textbf{\large Supplemental Material}
\end{center}

\section{Decoding in the Pauli frame}\label{sm:frame}

\subsection{Pauli-frame formulation}\label{sm:frame-formulation}

\textit{Error-mechanism representation.}
As in the main text, consider a $Z$-basis memory readout (the $X$-basis case is analogous) on a CSS code with $R$ syndrome extraction cycles, starting from $\ket{0}^{\otimes n}$ or an encoded state.

Because ancillas are measured and reset every cycle, propagating any elementary Pauli error through the remaining Clifford gates of its cycle leaves two outputs: an $X$-type error on the data qubits, and a set of $Z$-check outcomes flipped in that cycle.
Errors with neither effect are omitted on the $Z$-check side (for example, pure $Z$ data errors are handled symmetrically on the $X$-check side).
In a standard syndrome extraction circuit, every remaining error is either:
\begin{enumerate}
\item a \emph{check-measurement error} $(h,t)$, which leaves no data error and flips only $s_{h,t}$, with probability $p^{\mathrm{m}}_{h,t}$ and weight $w^{\mathrm{m}}_{h,t}=\ln[(1-p^{\mathrm{m}}_{h,t})/p^{\mathrm{m}}_{h,t}]$; or
\item a \emph{data error} $(\delta,t)$, which applies a nonzero $X$-type flip vector $v_\delta\in\Ftwo^n$ (flipping all subsequent anticommuting $Z$ checks, as well as the corresponding bits of the final readout $z$), with probability $p^{\mathrm{d}}_{\delta,t}$ and weight $w^{\mathrm{d}}_{\delta,t}=\ln[(1-p^{\mathrm{d}}_{\delta,t})/p^{\mathrm{d}}_{\delta,t}]$.
\end{enumerate}
Here $h\in\{1,\dots,m\}$ indexes the $Z$ checks, $t\in\{1,\dots,R\}$ indexes the cycles, and $\delta$ labels the data-error mechanism within a cycle (either a single-qubit error on a given data qubit at a given intra-cycle position, or a multi-qubit hook error, as detailed below).

For a CNOT-based extraction circuit, each type of error maps as follows:
\begin{itemize}
\item $X$ or $Y$ errors on a $Z$-check ancilla and $Z$-ancilla readout flips $\to$ check-measurement errors (as $Z$ ancillas are CNOT targets and do not propagate $X$ errors to data qubits);
\item single-qubit $X$ or $Y$ errors on data qubits and final data-qubit readout flips $\to$ single-qubit data errors;
\item two-qubit CNOT errors with $X$ components on both qubits of a data--$Z$-ancilla gate (e.g., $X_{\mathrm{data}}\otimes X_{\mathrm{anc}}$) $\to$ single-qubit data errors just before that check;
\item $X$ or $Y$ errors on an $X$-check ancilla $\to$ hook data errors propagated onto the remaining data qubits connected to that ancilla (generally multi-qubit).
\end{itemize}
Because distinct circuit errors can produce the same mechanism (e.g., a $Z$-ancilla $X$ error and a readout flip both yield $(h,t)$), we merge equivalent errors (same check flips and same data error up to $X$-type stabilizers) via $p_1\star p_2=p_1+p_2-2p_1p_2$ to obtain a single probability per mechanism.

Because a data error's effect on the current cycle depends on when it occurs relative to each check interaction, we track intra-cycle positions.
In each cycle, data qubit $i\in\{1,\dots,n\}$ interacts with its $d_i$ incident $Z$ checks in a fixed order, dividing the cycle into $d_i+1$ intervals $j\in\{0,\dots,d_i\}$, where interval $j$ lies immediately after the first $j$ interactions.

A single-qubit error in cycle $t$ in interval $j$ has $\delta=(i,j)$ and $v_\delta=e_i$ (the $i$th standard basis vector): it flips checks $j+1,\dots,d_i$ of qubit $i$ in cycle $t$ and all incident checks of qubit $i$ in cycles $t+1,\dots,R$.
Whereas the main text writes every data error as $(\delta,t)$ with intra-cycle timing encoded in $\delta$ (here $\delta=(i,j)$ for a single-qubit error), it is convenient below to separate the qubit index from the timing: setting $\sigma=(t,j)$, we abbreviate $((i,j),t)$ as $(i,\sigma)$, with probability $p^{\mathrm{d}}_{i,\sigma}=p^{\mathrm{d}}_{(i,j),t}$ and weight $w^{\mathrm{d}}_{i,\sigma}=w^{\mathrm{d}}_{(i,j),t}$.
For $t<R$, the boundary intervals $(t,d_i)$ and $(t+1,0)$ lie between the same two $Z$-check interactions and merge into one mechanism (so there are $Rd_i+1$ distinct intervals in total).
Initial data-preparation flips map to $\sigma=(1,0)$, and final data-readout flips map to $\sigma=(R,d_i)$.

Hook errors arise when an $X$ or $Y$ error on an $X$-check ancilla (from a gate, reset, or idle) propagates onto several data qubits during the cycle; they remain written as $(\delta,t)$, with each affected qubit in $\operatorname{supp}v_\delta$ at its fixed intra-cycle position.

Write $(D,M)$ for an error configuration consisting of a data-error set $D$ (elements $(\delta,t)$) and a check-measurement error set $M$ (elements $(h,t)$).
Let $f_t(D)\in\Ftwo^n$ denote the $X$-type Pauli frame---the cumulative bit-flip vector on the $n$ data qubits induced by $D$ after cycle $t$ (the $Z$-type Pauli frame in the $X$-basis case is defined analogously).
Starting from $f_0(D)=0$, it evolves over $t=1,\dots,R$ as
\begin{equation}
\begin{aligned}
f_t(D)&=f_{t-1}(D)\oplus\bigoplus_{\delta:\,(\delta,t)\in D}v_\delta,\\
f_R(D)&=\bigoplus_{(\delta,t)\in D}v_\delta.
\end{aligned}
\label{eq:sm-frame}
\end{equation}
For any configuration $(D,M)$, the noiseless outcome $\hat s_{h,t}(D)$ and noisy predicted outcome $s_{h,t}(D,M)$ of check $h$ in cycle $t$ are
\begin{equation}
\begin{aligned}
\hat s_{h,t}(D)&=\bigoplus_{(\delta,t')\in D}\nu_{h,t}(\delta,t'),\\
s_{h,t}(D,M)&=\hat s_{h,t}(D)\oplus\mathbf{1}\bigl[(h,t)\in M\bigr],
\end{aligned}
\label{eq:predicted}
\end{equation}
where $\mathbf{1}[\cdot]\in\{0,1\}$ is the indicator function, and $\nu_{h,t}(\delta,t')\in\{0,1\}$ indicates whether $(\delta,t')$ flips the outcome of check $h$ in cycle $t$: it equals $1$ if an odd number of qubits in check $h$'s support belong to $\operatorname{supp}v_\delta$ (when $t'<t$) or to the subset of $\operatorname{supp}v_\delta$ whose error positions precede check $h$'s interaction (when $t'=t$), and equals $0$ otherwise (including all $t'>t$).
Thus $(D,M)$ reproduces the recorded check outcome $s_{h,t}$ if and only if $s_{h,t}(D,M)=s_{h,t}$.
Writing $M(D)=\{(h,t):\hat s_{h,t}(D)\neq s_{h,t}\}$ for the measurement-error set determined by $D$ and the recorded check outcomes $\{s_{h,t}\}$, we recall the adjudication cost
\begin{equation}
c(D)=\sum_{(\delta,t)\in D} w^{\mathrm{d}}_{\delta,t}+\sum_{(h,t)\in M(D)} w^{\mathrm{m}}_{h,t}.
\label{eq:sm-cost}
\end{equation}

\textit{Reduction to data errors.}
We next show that error configurations $(D,M)$ reproducing every recorded check outcome and the final syndrome $H_Z z$ can be represented without loss by their data-error sets $D$ alone: $M$ is uniquely fixed by $D$, leaving only the final-readout constraint $H_Z f_R(D)=H_Z z$, and minimizing the negative log-probability is equivalent to minimizing $c(D)$ in Eq.~\eqref{eq:sm-cost}.
\begin{smlemma}[Reduction to data errors]\label{lem:completion}
Under the error-mechanism representation above, suppose the ideal initial $Z$ syndrome is zero (as for $\ket{0}^{\otimes n}$ or an encoded state, so $f_0(D)=0$).
Then $(D,M)\mapsto D$ is a bijection from the error configurations $(D,M)$ that reproduce every recorded check outcome $s_{h,t}$ and the final syndrome $H_Z z$ onto the data-error sets $D$ satisfying $H_Z f_R(D)=H_Z z$.
Its inverse is $D\mapsto(D,M(D))$ with $M(D)=\{(h,t):\hat s_{h,t}(D)\neq s_{h,t}\}$, and $-\ln\Pr[D,M(D)]=c(D)+\mathrm{const}$ with $c(D)$ as in Eq.~\eqref{eq:sm-cost}.
\end{smlemma}
\begin{proof}
Given $D$, Eq.~\eqref{eq:predicted} yields $s_{h,t}(D,M)=s_{h,t}$ for every $(h,t)$ if and only if $\mathbf{1}\bigl[(h,t)\in M\bigr]=\hat s_{h,t}(D)\oplus s_{h,t}$, forcing $M=M(D)$.
Because final data-readout flips are placed in $D$ at $\sigma=(R,d_i)$ rather than in $M$, the predicted final syndrome is $H_Z f_R(D)$, which matches the final syndrome $H_Z z$ if and only if $H_Z f_R(D)=H_Z z$.
Finally, because the error mechanisms are independent,
\begin{align*}
\Pr[D,M(D)]
&=\prod_{(\delta,t)\in D}\!p^{\mathrm{d}}_{\delta,t}\!\!\prod_{(\delta,t)\notin D}\!(1-p^{\mathrm{d}}_{\delta,t})\\
&\quad\times\prod_{(h,t)\in M(D)}\!p^{\mathrm{m}}_{h,t}\!\!\prod_{(h,t)\notin M(D)}\!(1-p^{\mathrm{m}}_{h,t})\\
&=\Pr[\emptyset,\emptyset]
  \prod_{(\delta,t)\in D}\!\frac{p^{\mathrm{d}}_{\delta,t}}{1-p^{\mathrm{d}}_{\delta,t}}
  \prod_{(h,t)\in M(D)}\!\frac{p^{\mathrm{m}}_{h,t}}{1-p^{\mathrm{m}}_{h,t}}\\
&=\Pr[\emptyset,\emptyset]\,\exp{-c(D)},
\end{align*}
where $\Pr[\emptyset,\emptyset]=\prod_{\delta,t}(1-p^{\mathrm{d}}_{\delta,t})\prod_{h,t}(1-p^{\mathrm{m}}_{h,t})$ is the no-error probability (independent of $D$), and the last equality uses $p/(1-p)=e^{-w}$ and Eq.~\eqref{eq:sm-cost}.
Taking $-\ln$ yields $-\ln\Pr[D,M(D)]=c(D)-\ln\Pr[\emptyset,\emptyset]=c(D)+\mathrm{const}$.
\end{proof}
Equivalently, when each check's detectors are defined as the consecutive outcome differences $s_{h,1}\oplus s_{h,0}$, $s_{h,t}\oplus s_{h,t-1}$ ($2\le t\le R$), and $(H_Z z)_h\oplus s_{h,R}$ with $s_{h,0}=0$, reproducing all detectors is equivalent to reproducing every $s_{h,t}$ and the final syndrome $H_Z z$.
Finding the most probable error configuration consistent with all detectors therefore reduces to
\begin{equation}
\begin{aligned}
\min_{D}\quad & c(D) \\
\text{subject to}\quad & H_Z f_R(D)=H_Z z.
\end{aligned}
\label{eq:sm-opt}
\end{equation}

\textit{Joint Pauli-frame extension.}
The formulation above treats the $X$- and $Z$-check sides separately, each tracking a single-type Pauli frame in $\Ftwo^n$.
For full joint decoding of both check families, the Pauli frame generalizes directly from $\Ftwo^n$ to $\Ftwo^{2n}$, tracking both $X$- and $Z$-type updates $(f^X_t,f^Z_t)$ on every data qubit.
Data errors then comprise single-qubit $X$, $Y$, and $Z$ errors together with multi-qubit (possibly mixed-Pauli) hook errors, while check-measurement errors act on the $X$- and $Z$-check outcomes separately.

Lemma~\ref{lem:completion} carries over verbatim: fixing the joint data-error set $D$ uniquely determines all noiseless $X$- and $Z$-check outcomes and thus $M(D)$, subject to the final parity constraints of both check families (e.g., from an exact final syndrome or Bell-product readout).

\subsection{Heuristic optimization}\label{sm:frame-opt}
Solving Eq.~\eqref{eq:sm-opt} exactly is generally intractable at large code sizes; we therefore minimize $c(D)$ heuristically in two stages: local optimization within a logical class, followed by stabilizer and logical shifts.

\textit{Local optimization within a logical class.}
Given a candidate $D$ satisfying $H_Z f_R(D)=H_Z z$, we lower $c(D)$ in Eq.~\eqref{eq:sm-opt} without changing its logical class (i.e., keeping $f_R(D)$ unchanged up to $X$-type stabilizers in $\mathcal{S}_X\subseteq\ker H_Z$), so that each logical class is represented by a low-cost configuration.
We alternate two local updates: exact dynamic-programming updates of the single-qubit errors on one qubit at a time, and local multi-qubit replacements that optimize hook errors.

For the single-qubit update, fix all multi-qubit hook errors in $D$ and all single-qubit errors on qubits other than $i$.
Updating only the single-qubit errors on qubit $i$ while keeping its final frame bit $f_R(D)_i$ fixed preserves $f_R(D)$ (and hence the logical class and final-syndrome constraint); optimizing their timing and multiplicity then reduces to a one-dimensional shortest-path problem solved exactly by Lemma~\ref{lem:dp}.
Specifically, order qubit $i$'s distinct intervals (after merging adjacent cycle boundaries $(t,d_i)$ and $(t+1,0)$ for $t<R$) in time as $\sigma_1,\dots,\sigma_{Rd_i+1}$, with $\sigma_1=(1,0)$ and $\sigma_{Rd_i+1}=(R,d_i)$, and let $(h_k,t_k)$ denote the check interaction immediately following $\sigma_k$ for $k=1,\dots,Rd_i$, with $r_{h_k,t_k}\in\{0,1\}$ denoting the fixed parity contribution to $(h_k,t_k)$ from all qubits other than $i$.
\begin{smlemma}[Exact single-qubit updates]\label{lem:dp}
Fix all multi-qubit hook errors in $D$ and all single-qubit errors on qubits other than $i$, with $\sigma_1,\dots,\sigma_{Rd_i+1}$, $(h_k,t_k)$, and $r_{h_k,t_k}$ defined as above.
Model the single-qubit error history of qubit $i$ as a path through a two-state trellis with states $f_{i,k}\in\{0,1\}$ ($k=0,\dots,Rd_i+1$) recording its Pauli-frame bit after $\sigma_k$, starting at $f_{i,0}=f_0(D)_i=0$ and ending at the fixed value $f_{i,Rd_i+1}=f_R(D)_i$.
Moving along the trellis in time order:
\begin{itemize}
\item each interval $\sigma_k$ ($k=1,\dots,Rd_i+1$) defines a state transition $f_{i,k-1}\to f_{i,k}$: any fixed hook error acting on qubit $i$ in $\sigma_k$ flips the state at no extra cost, and selecting single-qubit error $(i,\sigma_k)$ applies an additional flip with transition cost $w^{\mathrm{d}}_{i,\sigma_k}$;
\item at each check interaction $(h_k,t_k)$ ($k=1,\dots,Rd_i$), the noiseless outcome is $\hat s_{h_k,t_k}(D)=f_{i,k}\oplus r_{h_k,t_k}$, so state $f_{i,k}$ incurs measurement cost $w^{\mathrm{m}}_{h_k,t_k}$ if $\hat s_{h_k,t_k}(D)\neq s_{h_k,t_k}$ (i.e., $(h_k,t_k)\in M(D)$) and $0$ otherwise.
\end{itemize}
Up to an additive constant, $c(D)$ equals the total path cost on this two-state trellis, and its minimum is found exactly by dynamic programming (the Viterbi algorithm~\cite{viterbi1967error,forney1973viterbi}) in $O(Rd_i)$ operations.
\end{smlemma}
\begin{proof}
Let $g_k\in\{0,1\}$ be the parity of fixed hook errors acting on qubit $i$ in interval $\sigma_k$, and let $x_k=\mathbf{1}\bigl[(i,\sigma_k)\in D\bigr]\in\{0,1\}$ indicate whether the single-qubit error $(i,\sigma_k)$ is present ($k=1,\dots,Rd_i+1$).
Starting from $f_{i,0}=0$, the Pauli-frame bit obeys $f_{i,k}=f_{i,k-1}\oplus g_k\oplus x_k$, so the transition $(f_{i,k-1},f_{i,k})$ uniquely fixes $x_k=\mathbf{1}[f_{i,k}\oplus f_{i,k-1}\neq g_k]$.
By Eq.~\eqref{eq:predicted}, only the noiseless outcomes $\hat s_{h_k,t_k}(D)$ of the $Rd_i$ distinct checks touching qubit $i$ depend on $x_1,\dots,x_{Rd_i+1}$.
Since $\sigma_1,\dots,\sigma_k$ precede $(h_k,t_k)$ and $\sigma_{k+1},\dots,\sigma_{Rd_i+1}$ follow it, each has noiseless outcome $\hat s_{h_k,t_k}(D)=f_{i,k}\oplus r_{h_k,t_k}$.
Collecting all fixed terms (fixed data errors and checks not touching qubit $i$) into a constant $C$, Eq.~\eqref{eq:sm-cost} becomes
\begin{align*}
c(D)=C
&+\sum_{k=1}^{Rd_i+1} w^{\mathrm{d}}_{i,\sigma_k}\,\mathbf{1}\bigl[f_{i,k}\oplus f_{i,k-1}\neq g_k\bigr]\\
&+\sum_{k=1}^{Rd_i} w^{\mathrm{m}}_{h_k,t_k}\,\mathbf{1}\bigl[f_{i,k}\oplus r_{h_k,t_k}\neq s_{h_k,t_k}\bigr],
\end{align*}
which is precisely $C$ plus the path cost along the two-state trellis from $f_{i,0}=0$ to $f_{i,Rd_i+1}=f_R(D)_i$.

Because $x_k=\mathbf{1}[f_{i,k}\oplus f_{i,k-1}\neq g_k]$ gives a bijection between single-qubit error assignments $(x_1,\dots,x_{Rd_i+1})$ preserving $f_R(D)_i$ (i.e., satisfying $\bigoplus_{k=1}^{Rd_i+1}(g_k\oplus x_k)=f_R(D)_i$) and state sequences $(f_{i,1},\dots,f_{i,Rd_i})$ with fixed endpoints $f_{i,0}=0$ and $f_{i,Rd_i+1}=f_R(D)_i$, and each step-$k$ term depends only on $(f_{i,k-1},f_{i,k})$ (Markov property), the problem exhibits optimal substructure and can be solved by dynamic programming.
Define the DP table $V_k(f_{i,k})$ as the minimum cumulative cost over $(f_{i,1},\dots,f_{i,k-1})$ reaching state $f_{i,k}\in\{0,1\}$, with base case $V_0(0)=0$ and $V_0(1)=+\infty$.
The Viterbi recurrence updates
\begin{align*}
V_k(f_{i,k})&=\min_{f_{i,k-1}\in\{0,1\}}\!\Bigl\{V_{k-1}(f_{i,k-1})\\
&\quad+w^{\mathrm{d}}_{i,\sigma_k}\,\mathbf{1}[f_{i,k}\oplus f_{i,k-1}\neq g_k]\Bigr\}\\
&\quad+w^{\mathrm{m}}_{h_k,t_k}\,\mathbf{1}[f_{i,k}\oplus r_{h_k,t_k}\neq s_{h_k,t_k}]
\end{align*}
for $k=1,\dots,Rd_i$, and omits the measurement term at $k=Rd_i+1$ (as no check follows $\sigma_{Rd_i+1}$).
At each step we record the minimizing previous state $f_{i,k-1}$ for each $f_{i,k}\in\{0,1\}$, taking $O(1)$ operations; backtracking from the fixed endpoint $f_{i,Rd_i+1}=f_R(D)_i$ yields the optimal state sequence and hence the globally optimal single-qubit errors $x_k=\mathbf{1}[f_{i,k}\oplus f_{i,k-1}\neq g_k]$ in $O(Rd_i)$ total operations.
\end{proof}

Because Lemma~\ref{lem:dp} keeps all multi-qubit hook errors fixed, single-qubit updates alone cannot split, merge, or replace hook errors.
To optimize hook errors as well, we apply local multi-qubit replacements $D\mapsto D'=D\mathbin{\triangle}E$ (symmetric difference, accepted whenever $c(D')<c(D)$), implemented as precomputed \emph{cycle-boundary replacements}.
Each replacement acts at a single cycle boundary without changing any check outcome, and satisfies $\bigoplus_{(\delta,t)\in E}v_\delta\in\mathcal{S}_X$ so that the logical class and final-syndrome constraint are preserved.
Specifically, each replacement takes one of two forms:
\begin{enumerate}
\item \emph{Single-hook replacement:} one hook error and the single-qubit errors on the same qubits at that boundary, allowing the hook error to be split into single-qubit errors or merged back. For example, if a hook error $(\delta,t)$ flips $\{i_1,i_2,i_3\}$ at boundary intervals $\sigma_{i_1},\sigma_{i_2},\sigma_{i_3}$, setting $E=\{(\delta,t),(i_1,\sigma_{i_1}),(i_2,\sigma_{i_2}),(i_3,\sigma_{i_3})\}$ makes the flip vectors cancel to $0$.
\item \emph{Hook-pair replacement:} two hook errors $(\delta_1,t),(\delta_2,t)$ at the same boundary together with a small number of single-qubit errors at that boundary that cancel $v_{\delta_1}\oplus v_{\delta_2}$ up to an $X$-type stabilizer, allowing one hook error to replace another directly without splitting it into single-qubit errors first. For example, if $(\delta_1,t)$ flips $\{i_1,i_2,i_3\}$ and $(\delta_2,t)$ flips $\{i_1,i_2,i_4\}$, then $v_{\delta_1}\oplus v_{\delta_2}=e_{i_3}\oplus e_{i_4}$, so setting $E=\{(\delta_1,t),(\delta_2,t),(i_3,\sigma_{i_3}),(i_4,\sigma_{i_4})\}$ lets $D\mathbin{\triangle}E$ exchange the two hooks in a single step.
\end{enumerate}
All cycle-boundary replacement sets $E$ are precomputed once before decoding.
We alternate sweeps of Lemma~\ref{lem:dp} across all data qubits and greedy passes of cycle-boundary replacements until convergence (hyperparameters are given in Sec.~\ref{sm:stages}).

\textit{Stabilizer and logical shifts.}
Local optimization can still stop at a suboptimal representative within a logical class and cannot change the logical class itself.
To escape local minima and test competing logical classes, we shift the final frame by low-weight operators $L\in\ker H_Z$ from a precomputed dictionary comprising $X$-type stabilizers and nontrivial logical operators.
For each qubit $i\in\operatorname{supp}L$, pick one of qubit $i$'s $Rd_i+1$ distinct intervals $\sigma_i=(t_i,j_i)$ (after merging adjacent cycle boundaries), collect these assignments into $\boldsymbol{\sigma}=(\sigma_i)_{i\in\operatorname{supp}L}$, and set $E_L(\boldsymbol{\sigma})=\{(i,\sigma_i):i\in\operatorname{supp}L\}$.
Applying the shift replaces $D$ with the symmetric difference $D'(\boldsymbol{\sigma})=D\mathbin{\triangle}E_L(\boldsymbol{\sigma})$ (adding $(i,\sigma_i)$ if absent and removing it if present).
Since $f_R(D'(\boldsymbol{\sigma}))=f_R(D)\oplus L$ and $H_Z L=0$, the final-syndrome constraint $H_Z f_R(D'(\boldsymbol{\sigma}))=H_Z z$ is preserved.
By Eq.~\eqref{eq:predicted}, each noiseless check outcome changes to $\hat s_{h,t}(D'(\boldsymbol{\sigma}))=\hat s_{h,t}(D)\oplus\eta_{h,t}(\boldsymbol{\sigma})$, where $\eta_{h,t}(\boldsymbol{\sigma})=\bigoplus_{i\in\operatorname{supp}L}\nu_{h,t}((i,j_i),t_i)\in\{0,1\}$ is the parity of the flips in $E_L(\boldsymbol{\sigma})$ seen by check $h$ in cycle $t$.
Whenever $\eta_{h,t}(\boldsymbol{\sigma})=1$, check $(h,t)$ enters $M(D')$ with cost $+w^{\mathrm{m}}_{h,t}$ if $\hat s_{h,t}(D)=s_{h,t}$, and leaves $M(D')$ with cost $-w^{\mathrm{m}}_{h,t}$ if $\hat s_{h,t}(D)\neq s_{h,t}$.
Summing the data and measurement cost changes yields the exact pre-reoptimization cost difference $\Delta(\boldsymbol{\sigma})=c(D'(\boldsymbol{\sigma}))-c(D)$:
\begin{equation}
\Delta(\boldsymbol{\sigma})=\sum_{i\in\operatorname{supp}L}u_i(\sigma_i)+\sum_{h,t}w^{\mathrm{m}}_{h,t}\bigl(1-2\cdot\mathbf{1}\bigl[\hat s_{h,t}(D)\neq s_{h,t}\bigr]\bigr)\,\eta_{h,t}(\boldsymbol{\sigma}),
\label{eq:shift}
\end{equation}
where $u_i(\sigma_i)=w^{\mathrm{d}}_{i,\sigma_i}\bigl(1-2\cdot\mathbf{1}\bigl[(i,\sigma_i)\in D\bigr]\bigr)$ is the cost change of adding or removing $(i,\sigma_i)$.

To screen candidate operators $L$, we approximate $\min_{\boldsymbol{\sigma}}\Delta(\boldsymbol{\sigma})$ via multi-start coordinate descent~\cite{wright2015coordinate} over $\boldsymbol{\sigma}$.
We initialize $\boldsymbol{\sigma}$ either uniformly at a cycle boundary or by setting $\sigma_i=\arg\min u_i(\sigma_i)$ independently for each $i\in\operatorname{supp}L$.
From each start, we sweep over $i\in\operatorname{supp}L$, updating each $\sigma_i$ to minimize $\Delta(\boldsymbol{\sigma})$ with all other coordinates fixed, and retain the lowest $\Delta(\boldsymbol{\sigma})$ found.

The shift search iterates for up to $N_{\mathrm{pass}}$ passes.
In each pass, we screen candidate operators $L$ via the multi-start coordinate descent above on the current $D$, rank them by their resulting $\Delta(\boldsymbol{\sigma})$, and (for each candidate configuration) select up to $K$ shifts with the smallest $\Delta(\boldsymbol{\sigma})$ below a threshold $\Delta_{\max}$, applying each followed by full local optimization.
Allowing $\Delta_{\max}>0$ retains shifts that initially raise $c(D)$ before hook merges or single-qubit updates lower it.
The shift yielding the lowest re-optimized cost is accepted to update $D$ if it strictly lowers $c(D)$; configurations with no accepted shift terminate early.
Sec.~\ref{sm:stages} gives $(\Delta_{\max},K,N_{\mathrm{pass}})$ for each code.

\textit{Joint refinement.}
Under the $\Ftwo^{2n}$ joint formulation of Sec.~\ref{sm:frame-formulation}, Lemma~\ref{lem:dp} generalizes directly to a four-state trellis over $\{I,X,Y,Z\}$, ordered along all $d^X_i+d^Z_i$ incident $X$ and $Z$ checks per cycle.
Transition costs then incorporate the $X$-, $Y$-, and $Z$-error probabilities directly, and the Viterbi algorithm still finds the exact shortest path in $O\bigl(R(d^X_i+d^Z_i)\bigr)$ operations.

\subsection{Spacetime cochain formulation}\label{sm:frame-cochain}

We now present the algebraic framework for Pauli-frame adjudication via spacetime complexes \cite{dennis2002topological,delfosse2023spacetime,hillmann2025fault,pesah2025fault,xu2026theory}. The construction begins with phenomenological noise and then extends to circuit-level noise. Throughout this subsection, $+$ denotes $\Ftwo$ addition and $\oplus$ denotes direct sums of vector spaces and cochain complexes.

\textit{Phenomenological spacetime complex.}
Let $H_X\in\Ftwo^{m_X\times n}$ and $H_Z\in\Ftwo^{m\times n}$ be the matrices of the $X$- and $Z$-type stabilizer generators of the $n$-qubit CSS code. Following Ref.~\cite{li2026invariants}, we write the code as the cochain complex
\begin{align}
 C^\bullet:\qquad
 \underbrace{\Ftwo^{m_X}}_{C^0}
 \xrightarrow{\ \delta^0=H_X^\top\ }
 \underbrace{\Ftwo^n}_{C^1}
 \xrightarrow{\ \delta^1=H_Z\ }
 \underbrace{\Ftwo^{m}}_{C^2},
 \qquad \delta^1\delta^0=0 .
 \label{eq:pfa-css}
\end{align}
Each basis vector of $C^1$ corresponds to a data qubit. Its coboundary lists the $Z$ checks that detect an $X$ error on that qubit. With ideal measurements, an error $e\in C^1$ gives the syndrome $s=\delta^1e$, and a candidate correction $a$ with $\delta^1a=s$ leaves the cocycle $e+a$. The correction succeeds if and only if $e+a\in\mathcal S_X=\operatorname{im}\delta^0$, the space of $X$ stabilizers. For any two candidates $a,a'$ with syndrome $s$, their difference $a+a'$ represents a class in
\begin{align}
 H^1(C)=\ker\delta^1/\operatorname{im}\delta^0.
 \label{eq:pfa-code-class}
\end{align}
For $s\ne 0$, neither candidate is itself a cocycle. They give the same logical correction precisely when $a+a'$ is a coboundary.

A change in a check outcome can arise from a data error or a measurement error~\cite{dennis2002topological}. Consider $R$ syndrome-extraction rounds with recorded outcomes $s_t=(s_{h,t})_{h=1}^m\in C^2$, where $h\in\{1,\ldots,m\}$ indexes the $Z$-check generators. In the phenomenological model, the unknown physical error history consists of data-qubit $X$ flips $a_t\in C^1$ immediately before round $t$ for $1\le t\le R$, final readout flips $a_{R+1}\in C^1$, and check-measurement flips $\mu_t\in C^2$ in round $t$ for $1\le t\le R$. With initial syndrome $\hat s_0=s_0=0$, the noiseless syndrome $\hat s_t\in C^2$ and the recorded outcome $s_t$ satisfy
\begin{align}
 \hat s_t=\hat s_{t-1}+H_Za_t,\qquad
 s_t=\hat s_t+\mu_t\qquad(1\le t\le R).
 \label{eq:pfa-record}
\end{align}
After the $R$ syndrome-extraction rounds, measuring all data qubits in the $Z$ basis yields the final readout $z\in\Ftwo^n$. With readout errors $a_{R+1}$, the final Pauli frame is $f=\sum_{t=1}^{R+1}a_t\in C^1$ and the final syndrome is $s_{R+1}=H_Zz=H_Zf$. Neither endpoint has an independent check-measurement error, so $\mu_0=\mu_{R+1}=0$. Comparing consecutive outcomes gives the detectors noted below Lemma~\ref{lem:completion},
\begin{align}
 (\Delta s)_t=s_{t-1}+s_t=H_Za_t+\mu_{t-1}+\mu_t
 \qquad (1\le t\le R+1).
 \label{eq:pfa-detectors}
\end{align}
To express these repeated measurements in cochain language, let $T^\bullet$ be the two-term cochain complex of the time interval relative to its endpoints,
\begin{align}
 T^\bullet:\quad T^0=\Ftwo^R\xrightarrow{\ \delta_T\ }T^1=\Ftwo^{R+1},
 \qquad (\delta_T y)_t=y_{t-1}+y_t,\qquad y_0=y_{R+1}=0 .
 \label{eq:pfa-time}
\end{align}
The spacetime complex is the homological product of $C^\bullet$ and $T^\bullet$~\cite{hillmann2025fault,xu2026lifting},
\begin{align}
 K^\bullet=C^\bullet\otimes T^\bullet:\quad
 K^0\xrightarrow{d^0}K^1\xrightarrow{d^1}K^2\xrightarrow{d^2}K^3,
 \qquad d=\delta\otimes I+I\otimes\delta_T .
 \label{eq:pfa-product}
\end{align}
Here $K^j=(C^{j-1}\otimes T^1)\oplus(C^j\otimes T^0)$, where $C^j=0$ outside degrees $0,1,2$.

Returning to Eq.~\eqref{eq:pfa-detectors}, we collect the data and measurement errors into a single spacetime cochain,
\begin{align}
 \begin{aligned}
 a&=(a_1,\ldots,a_{R+1})\in C^1\otimes T^1,\qquad
 \mu=(\mu_1,\ldots,\mu_R)\in C^2\otimes T^0,\\
 u&=(a,\mu)\in K^2=(C^1\otimes T^1)\oplus(C^2\otimes T^0).
 \end{aligned}
 \label{eq:pfa-history}
\end{align}
Since $d^2$ acts on the two summands of $K^2$ as $H_Z\otimes I$ and $I\otimes\delta_T$, its action on $u$ reproduces Eq.~\eqref{eq:pfa-detectors} term by term,
\begin{align}
 (d^2u)_t=H_Za_t+\mu_{t-1}+\mu_t=(\Delta s)_t
 \qquad (1\le t\le R+1).
 \label{eq:pfa-spacetime-syndrome}
\end{align}
Thus the error history is represented by the $2$-cochain $u=(a,\mu)\in K^2$ whose coboundary is the detector record $d^2u=\Delta s\in K^3=C^2\otimes T^1$. Just as ideal-measurement decoding operates on $C^\bullet$ in Eq.~\eqref{eq:pfa-css}, phenomenological decoding proceeds in the same way on $K^\bullet$ in Eq.~\eqref{eq:pfa-product}. In particular, BP~\cite{muller2025improved} applies with $d^2$ in place of $H_Z$, $\Delta s$ in place of $s$, and the data and measurement error probabilities. For noiseless final readout we omit the columns for $a_{R+1}$.

Since $\ker\delta_T=0$ and $\operatorname{im}\delta_T$ consists of the even-weight vectors in $T^1$, we have $H^0(T)=0$ and the coordinate sum $v\mapsto\sum_{t=1}^{R+1}v_t$ gives an isomorphism $H^1(T)\cong\Ftwo$. By the K\"unneth formula over $\Ftwo$, this coordinate sum induces the isomorphism $H^2(K)\cong H^1(C)\otimes H^1(T)\cong H^1(C)$ stated below.

\begin{smlemma}\label{lem:pfa-time}
The final frame induces an isomorphism
\begin{align}
 H^2(K)=\ker d^2/\operatorname{im} d^1\xrightarrow{\ \cong\ }H^1(C),\qquad
 [(b,\xi)]\longmapsto\left[\sum_{t=1}^{R+1} b_t\right].
 \label{eq:pfa-isomorphism}
\end{align}
\end{smlemma}

If $u=(a,\mu)$ and $u'=(a',\mu')$ match the same detector outcomes, then $u+u'$ is a cocycle and their final frames $f=\sum_{t=1}^{R+1}a_t$ and $f'=\sum_{t=1}^{R+1}a'_t$ satisfy
\begin{align}
 u+u'\in\operatorname{im} d^1
 \quad\Longleftrightarrow\quad
 f+f'\in\mathcal S_X.
 \label{eq:pfa-class}
\end{align}
Thus the final frames suffice to compare logical classes without knowing the actual error history. Explicitly, for $(q,y)\in K^1=(C^0\otimes T^1)\oplus(C^1\otimes T^0)$, the coboundary $d^1$ is
\begin{align}
 d^1(q,y)=
 \bigl((H_X^\top q_t+y_{t-1}+y_t)_{t=1}^{R+1},\ (H_Zy_t)_{t=1}^{R}\bigr),
 \qquad y_0=y_{R+1}=0 .
 \label{eq:pfa-boundary}
\end{align}
In a different setting, the same homological product is used in CSS code construction for distance balancing and weight reduction~\cite{hastings2017weight,evra2022decodable,hastings2021quantum}.

This cochain framework covers ideal measurements on $C^\bullet$ as well as noisy syndromes. Here we show how Pauli-frame adjudication operates on $K^\bullet$ and extend it to circuit-level noise later. In the phenomenological specialization of Sec.~\ref{sm:frame-formulation}, each data error in $D$ is a flip $(i,t)$ before round $t$ with indicator vector $a_t(D)\in C^1$. For noiseless final readout we set $a_{R+1}(D)=0$, whereas noisy final readout flips enter $a_{R+1}(D)$. In either case, the frame of Eq.~\eqref{eq:sm-frame} satisfies $f_t(D)=\sum_{\tau=1}^t a_\tau(D)$ for $t<R$ and $f_R(D)=\sum_{\tau=1}^{R+1} a_\tau(D)$, while Eq.~\eqref{eq:pfa-record} gives the measurement-error indicator $\mu_t(D)=s_t+H_Z\bigl(f_{t-1}(D)+a_t(D)\bigr)$ of $M(D)$ for $1\le t\le R$. On the slice $d^2u=\Delta s$, the injectivity $\ker\delta_T=0$ is the algebraic reason why $D$ and $s_1,\ldots,s_R$ uniquely determine $M(D)$ in Lemma~\ref{lem:completion}, producing a unique completed cochain $u(D)=(a(D),\mu(D))\in K^2$ and leaving only the final-readout constraint $H_Zf_R(D)=H_Zz$ of Eq.~\eqref{eq:sm-opt}.

Both optimization stages of Sec.~\ref{sm:frame-opt} translate directly to $K^\bullet$. Updating the single-qubit errors on qubit $i$ while keeping $f_R(D)_i$ fixed shifts the partial sum $\sum_{\tau=1}^t a_\tau(D)$ by $x_t e_i$ for $0\le t\le R+1$ with $x_0=x_{R+1}=0$, where $x_R$ may be nonzero under noisy final readout and vanishes when final readout is noiseless. By Eqs.~\eqref{eq:pfa-record} and~\eqref{eq:pfa-boundary}, this adds the coboundary $u(D')+u(D)=d^1(0,y)$ with $y_t=x_t e_i$. Thus Lemma~\ref{lem:dp} minimizes $c(D)$ exactly over coboundaries in $\operatorname{im} d^1$ supported on qubit $i$'s time trajectory without leaving the logical class. For a shift $D'=D\mathbin{\triangle}E_L$ by an operator $L\in\ker H_Z$ that places each flip $i\in\operatorname{supp} L$ at time $t_i\in\{1,\ldots,R+1\}$, with $t_i\le R$ when final readout is noiseless, Eq.~\eqref{eq:pfa-record} gives $u(D')+u(D)=(b,\pi)$ with
\begin{align}
 b_t=\sum_{i\in\operatorname{supp} L:\,t_i=t}e_i\quad(1\le t\le R+1),\qquad
 \pi_t=H_Z\sum_{i\in\operatorname{supp} L:\,t_i\le t}e_i\quad(1\le t\le R).
 \label{eq:pfa-distributed}
\end{align}
The individual $b_t$ need not lie in $\ker H_Z$, yet $\pi_{t-1}+\pi_t=H_Z b_t$ for $1\le t\le R$ and $\pi_R+H_Zb_{R+1}=H_ZL=0$, so $(b,\pi)$ is a spacetime cocycle in $\ker d^2$. By Lemma~\ref{lem:pfa-time}, its cohomology class is $[L]\in H^1(C)$ for every choice of times $t_i$. A stabilizer shift $L\in\mathcal S_X$ therefore adds a coboundary in $\operatorname{im} d^1$ to reach another representative of the same logical class, whereas a nontrivial logical shift $L\notin\mathcal S_X$ moves to another logical class.

\textit{Circuit-level spacetime complex.}
Under circuit-level noise, $K^2=(C^1\otimes T^1)\oplus(C^2\otimes T^0)$ has basis vectors only for single-qubit data flips $(a_t)_i$ before round $t$, final readout flips $(a_{R+1})_i$, and single-check measurement flips $(\mu_t)_h$. After merging equivalent faults via $p_1\star p_2=p_1+p_2-2p_1p_2$ as in Sec.~\ref{sm:frame-formulation}, the remaining data-error mechanisms $(\delta,t)$ in round $t\in\{1,\ldots,R\}$ consist of single-qubit flips between check interactions within round $t$ and multi-qubit hook errors propagated from ancillas. Let $V$ be the $\Ftwo$-vector space spanned by these additional mechanisms, with one basis vector $\zeta\in V$ for each such $(\delta,t)$.

A mechanism $(\delta,t)$ corresponding to a basis vector $\zeta\in V$ applies a net data flip $v_\delta\in C^1$ and flips the round-$t$ check outcomes recorded by the vector $\nu_t(\delta)=(\nu_{h,t}(\delta,t))_{h=1}^m\in C^2$ from Eq.~\eqref{eq:predicted}. Placing $v_\delta$ at the start of round $t$ inside $K^2$ would flip all checks in $H_Zv_\delta$, so adding the round-$t$ measurement adjustment $\nu_t(\delta)+H_Zv_\delta$ reproduces the exact round-$t$ check flips, while ancilla resets ensure that all later rounds see $H_Zv_\delta$. Since Pauli propagation through Clifford gates is $\Ftwo$-linear, setting all coordinates outside round $t$ to zero and taking
\begin{align}
 B\zeta=(b,\xi),\qquad b_t=v_\delta,\qquad \xi_t=\nu_t(\delta)+H_Z v_\delta
 \label{eq:pfa-B}
\end{align}
on each basis vector $\zeta\in V$ extends to a linear map $B:V\to K^2$. By construction, $B\zeta$ produces the same detector record $d^2(B\zeta)$ and final Pauli frame as $\zeta$. For instance, a single-qubit error $((i,j),t)$ in an intermediate interval $j\in\{1,\ldots,d_i-1\}$ of Sec.~\ref{sm:frame-formulation} has $b_t=e_i$, while $\xi_t$ marks the first $j$ checks incident to qubit $i$ that already acted before interval $j$.

In $K^\bullet$, $K^2$ holds error histories, $K^3$ holds detectors, and $K^1$ generates coboundaries between equivalent histories. A circuit-level error history pairs phenomenological mechanisms $u\in K^2$ with circuit mechanisms $\zeta\in V$, each keeping its own coordinate and physical weight, so we enlarge $K^2$ to the direct sum $K_{\mathrm{circ}}^2=K^2\oplus V$ with detector map $d_{\mathrm{circ}}^2(u,\zeta)=d^2(u+B\zeta)\in K^3$. Since $(0,\zeta)$ and $(B\zeta,0)$ have the same physical effect, their difference $(B\zeta,\zeta)$ lies in $\ker d_{\mathrm{circ}}^2$ and must be trivial in cohomology. We therefore enlarge $K^1$ to $K_{\mathrm{circ}}^1=K^1\oplus V$ with $d_{\mathrm{circ}}^1(x,\zeta)=(d^1x+B\zeta,\zeta)$ for $x\in K^1$, so that $d_{\mathrm{circ}}^1(0,\zeta)=(B\zeta,\zeta)$ makes every replacement between $\zeta$ and $B\zeta$ a coboundary. Keeping $K^0$ and $K^3$ unchanged gives the circuit-level cochain complex $K_{\mathrm{circ}}^\bullet$ and vertical projection $P:K_{\mathrm{circ}}^\bullet\to K^\bullet$,
\begin{align}
\begin{tikzcd}[ampersand replacement=\&,column sep=3.8em,row sep=2.5em,cells={nodes={inner sep=3.5pt}}]
 K^0 \arrow[r,"d_{\mathrm{circ}}^0"] \arrow[d,equal] \&
 K^1\oplus V \arrow[r,"d_{\mathrm{circ}}^1"] \arrow[d,"\mathrm{pr}_1"'] \&
 K^2\oplus V \arrow[r,"d_{\mathrm{circ}}^2"] \arrow[d,"{[I\ \ B]}"] \&
 K^3 \arrow[d,equal] \\
 K^0 \arrow[r,"d^0"'] \& K^1 \arrow[r,"d^1"'] \& K^2 \arrow[r,"d^2"'] \& K^3
\end{tikzcd}
\label{eq:pfa-projection}
\end{align}
with coboundaries
\begin{align}
 d_{\mathrm{circ}}^0=\begin{pmatrix}d^0\\0\end{pmatrix},\qquad
 d_{\mathrm{circ}}^1=\begin{pmatrix}d^1&B\\0&I\end{pmatrix},\qquad
 d_{\mathrm{circ}}^2=\begin{pmatrix}d^2&d^2 B\end{pmatrix}.
 \label{eq:pfa-circuit-maps}
\end{align}
From Eq.~\eqref{eq:pfa-circuit-maps}, we have $d_{\mathrm{circ}}^1 d_{\mathrm{circ}}^0=0$ and $d_{\mathrm{circ}}^2 d_{\mathrm{circ}}^1=(d^2 d^1,\ d^2B+d^2B)=0$ over $\Ftwo$, confirming that $K_{\mathrm{circ}}^\bullet$ is a cochain complex. A straightforward check shows that $P$ is a surjective cochain map whose kernel $0\to V\xrightarrow{\cong}V\to 0$ has zero cohomology, so $P$ induces an isomorphism on cohomology and combines with Lemma~\ref{lem:pfa-time} to give the following result.

\begin{smlemma}\label{lem:pfa-circuit}
Writing $B\zeta=(b,\xi)$ as in Eq.~\eqref{eq:pfa-B}, the cochain map $P$ induces the isomorphisms
\begin{align}
 \begin{aligned}
 H^2(K_{\mathrm{circ}}) &\xrightarrow{\ P_*\ } H^2(K) &&\xrightarrow{\ \cong\ } H^1(C),\\
 [((a,\mu),\zeta)] &\longmapsto [(a+b,\mu+\xi)] &&\longmapsto
 \left[\sum_{t=1}^{R+1}(a_t+b_t)\right].
 \end{aligned}
 \label{eq:pfa-circuit-iso}
\end{align}
\end{smlemma}

For repeated CSS syndrome extraction, adjoining $V$ directly to $K^\bullet$ keeps both the projection $P$ and the cohomology isomorphism in Lemma~\ref{lem:pfa-circuit} explicit.

On $K_{\mathrm{circ}}^\bullet$, Pauli-frame adjudication operates in the same way. Each data-error set $D$ corresponds bijectively to $(a(D),\zeta(D))\in(C^1\otimes T^1)\oplus V$, where flips $((i,0),t)$ before round $t$ enter $a_t(D)$, final readout flips $((i,d_i),R)$ enter $a_{R+1}(D)$, and all intermediate single-qubit and hook mechanisms enter $\zeta(D)$. Writing $B\zeta(D)=(b(D),\xi(D))$ with $b_{R+1}(D)=0$, the Pauli frame $f_t(D)$ of Eq.~\eqref{eq:sm-frame} satisfies $f_t(D)=f_{t-1}(D)+a_t(D)+b_t(D)$ for $t<R$ and $f_R(D)=\sum_{t=1}^{R+1}(a_t(D)+b_t(D))$, while the predicted syndrome $\hat s_t(D)$ of Eq.~\eqref{eq:predicted} and the measurement indicator $\mu_t(D)$ of $M(D)$ satisfy
\begin{align}
 \hat s_t(D)=H_Z\bigl(f_{t-1}(D)+a_t(D)+b_t(D)\bigr)+\xi_t(D),\qquad
 \mu_t(D)=s_t+\hat s_t(D)\qquad (1\le t\le R).
 \label{eq:pfa-circ-completion}
\end{align}
Thus the completed candidate cochain $((a(D),\mu(D)),\zeta(D))\in K_{\mathrm{circ}}^2$ reproduces all intermediate outcomes $s_1,\ldots,s_R$, and evaluating $d_{\mathrm{circ}}^2$ leaves the single final-readout constraint $H_Zf_R(D)=H_Zz$ of Lemma~\ref{lem:completion}, scored by $c(D)$ in Eq.~\eqref{eq:sm-cost}. Adding $d_{\mathrm{circ}}^1(0,\zeta)=(B\zeta,\zeta)$ replaces a circuit mechanism by its spacetime representation in $K^2$, preserving all detectors and the final frame while changing $c(D)$. By Lemma~\ref{lem:pfa-circuit}, both the single-qubit updates of Lemma~\ref{lem:dp} over all $Rd_i+1$ intervals and the local hook replacements $D\mapsto D\mathbin{\triangle}E$ in Sec.~\ref{sm:frame-opt} add coboundaries in $\operatorname{im} d_{\mathrm{circ}}^1$, whereas a shift $D'(\boldsymbol{\sigma})=D\mathbin{\triangle}E_L(\boldsymbol{\sigma})$ adds a circuit-level cocycle in $\ker d_{\mathrm{circ}}^2$ whose class in $H^2(K_{\mathrm{circ}})$ maps to $[L]$ under Eq.~\eqref{eq:pfa-circuit-iso} for every timing assignment $\boldsymbol{\sigma}$.

\section{The \dec{} decoder}\label{sm:stages}

\dec{} combines cross-basis belief propagation (BP) with the Pauli-frame adjudication framework of Sec.~\ref{sm:frame}, yielding an efficient, training-free decoder.
For each shot, it first runs a fast BP pass on the opposite check family to update the per-shot priors (and adjudication weights), then generates candidate error configurations through a four-stage cascade---a fast layered-BP filter, a single-basis memory-BP ensemble, coupled two-basis BP and coupled sweeps, and a retry ensemble with single-basis prior sweeps---falling back to boundary completions and BP+OSD-CS if no stage converges, and running a final coupled search when a shot is decided by the stage-(iv) prior sweeps or fallback completions.
Every candidate retained after stage~(i) is refined and priced in the Pauli frame (Sec.~\ref{sm:frame-opt}) under the per-shot priors, and the lowest-cost configuration is returned.
Section~\ref{sm:stages-cand} describes how the stages generate candidates, and Sec.~\ref{sm:stages-config} gives the search budgets used in the benchmarks.

\subsection{Candidate generation}\label{sm:stages-cand}

\textit{Per-shot cross-basis priors.}
To let single-basis BP (and the adjudication weights in Eq.~\eqref{eq:sm-cost}) draw on information from both bases without running full joint decoding, we follow the idea of exploiting $X$/$Z$ correlations in CSS decoding~\cite{delfosse2014correlations}: physical errors such as $Y$ errors and correlated ancilla errors flip both check families, so before stage~(i) we run a fast BP pass on the $X$-check decoding graph and use its posteriors to reweight the per-shot priors on the $Z$-check graph (the $X$-check side is treated analogously).

Each error mechanism $a$ of the $Z$-check decoding graph---either a data error $(\delta,t)$ or a check-measurement error $(h,t)$---merges a set $S_a$ of independent elementary error events $e$ with static probabilities $p_e$, so $a$ occurs if and only if an odd number of events in $S_a$ occur (i.e., $a=\bigoplus_{e\in S_a}e$).
We update each $p_e$ to $p'_e$ using the $X$-check BP output as follows:

If $e$ does not affect the $X$ checks, it keeps $p'_e=p_e$.
If $e$ affects the $X$ checks, we update $p_e$ using the posterior from the $X$-check BP run on the $X$-check detector outcomes $\mathbf{s}^X$.
Because $X$-check BP returns the posterior marginal $q(u_e)=\Pr[u_e=1\mid\mathbf{s}^X]$ of the merged error mechanism $u_e$ containing $e$---which may also include other independent events with the same $X$-check flips---we convert $q(u_e)$ back to $e$.
Specifically, let $r_e\in\{0,1\}$ be the $\Ftwo$-sum of those other events, with $p_{r_e}=\Pr[r_e=1]$, so that $u_e=e\oplus r_e$ has static prior $\pi(u_e)=p_e\star p_{r_e}$.
By total probability and Bayes' rule,
\begin{equation}
\Pr[e=1\mid\mathbf{s}^X]
=q(u_e)\,\frac{p_e(1-p_{r_e})}{\pi(u_e)}
+\bigl[1-q(u_e)\bigr]\,\frac{p_e p_{r_e}}{1-\pi(u_e)}
=\frac{p_e\,q(u_e)}{\pi(u_e)}+O\!\left(\frac{p_e p_{r_e}}{\pi(u_e)}\right).
\end{equation}
Dropping this remainder (which is small relative to the leading term at low error rates unless $q(u_e)$ is vanishingly small) gives the rescaled event probability $p'_e=p_e\,q(u_e)/\pi(u_e)$.

Finally, since $a=\bigoplus_{e\in S_a}e$, combining the updated probabilities $\{p'_e\}_{e\in S_a}$ (treated as independent) yields the per-shot prior
\begin{equation}
p'_a=\frac{1}{2}\left[1-\prod_{e\in S_a}\bigl(1-2p'_e\bigr)\right],\qquad
p'_e=\begin{cases}
p_e\,q(u_e)/\pi(u_e), & \text{if } e \text{ affects } X \text{ checks},\\
p_e, & \text{otherwise},
\end{cases}
\label{eq:priors}
\end{equation}
which updates both the $Z$-check decoding graph and the log-likelihood-ratio weights $w^{\mathrm{d}}_{\delta,t},w^{\mathrm{m}}_{h,t}$ in Eq.~\eqref{eq:sm-cost}.

\textit{Coupled two-basis BP.}
The one-way prior pass of Eq.~\eqref{eq:priors} runs the opposite-basis BP only once before stage~(i), with no feedback from the memory basis; on hard shots where that pass does not converge or leaves competing explanations unresolved, its fixed posteriors cannot disambiguate the shared physical errors.
To resolve such ambiguities jointly without constructing a full combined decoding graph, stage~(iii) and the final coupled search couple the two single-basis decoding graphs.
As above, the two bases share a pool of independent elementary error events $\{e\}$ with static priors $\{p_e\}$: each error mechanism $a$ of either decoding graph merges a set $S_a$ of elementary events; partitioning $S_a$ into the subset $S_a^{\mathrm{shared}}$ also seen by the opposite basis and the unshared subset $S_a\setminus S_a^{\mathrm{shared}}$ seen only by that basis, we write $a=\bigoplus_{e\in S_a^{\mathrm{shared}}}e\oplus\rho_a$, where $\rho_a=\bigoplus_{e\in S_a\setminus S_a^{\mathrm{shared}}}e$ has static probability $p_{\rho_a}$.

Each coupled-BP iteration runs one layered-BP sweep on the memory basis, followed by one on the opposite basis if the memory basis has not converged.
After each sweep, check evidence is passed through the shared events to update the other basis's priors.
To illustrate the update from the $X$-check graph to the $Z$-check graph (the reverse direction is analogous), after a sweep on the $X$-check graph we compute the sum of incoming check-to-variable log-likelihood ratios $\sum_{c\ni a}\ell_{c\to a}$ at each mechanism $a$ by subtracting its prior and memory terms from its total log-likelihood ratio (where $\ell_{c\to a}=\ln[\Pr(c\mid a=0)/\Pr(c\mid a=1)]$).
Converting this sum gives the likelihood ratio $\lambda_a=e^{-\sum_{c\ni a}\ell_{c\to a}}\approx\Pr[\mathbf{s}^X\mid a=1]/\Pr[\mathbf{s}^X\mid a=0]$, where $\mathbf{s}^X$ denotes the $X$-check detector outcomes as above.
For each shared event $e\in S_a^{\mathrm{shared}}$, by the parity rule of Eq.~\eqref{eq:priors}, the probability that the remaining components of $a$ have odd parity is
\begin{equation*}
p_{a\oplus e}=\Pr[a\oplus e=1]=\frac{1}{2}\left[1-(1-2p_{\rho_a})\prod_{x\in S_a^{\mathrm{shared}}\setminus\{e\}}\bigl(1-2\tilde p_x\bigr)\right],
\end{equation*}
where $\tilde p_x$ is the latest probability of event $x$ received from the $Z$-check graph (initialized to the static prior $p_x$ at the start of each leg and updated to $p^{\mathrm{opp}}_x$, defined below, after each exchange).
Since $\mathbf{s}^X$ depends only on $a=e\oplus(a\oplus e)$, summing over $a\oplus e\in\{0,1\}$ (independent of $e$) gives the extrinsic likelihood ratio from $a$ to $e$:
\begin{equation}
\frac{\Pr[\mathbf{s}^X\mid e=1]}{\Pr[\mathbf{s}^X\mid e=0]}
=\frac{(1-p_{a\oplus e})\Pr[\mathbf{s}^X\mid a=1]+p_{a\oplus e}\Pr[\mathbf{s}^X\mid a=0]}{p_{a\oplus e}\Pr[\mathbf{s}^X\mid a=1]+(1-p_{a\oplus e})\Pr[\mathbf{s}^X\mid a=0]}
\approx\frac{(1-p_{a\oplus e})\lambda_a+p_{a\oplus e}}{(1-p_{a\oplus e})+p_{a\oplus e}\lambda_a}
\equiv m_{a\to e}.
\label{eq:coupled}
\end{equation}
Each shared event $e$ belongs to a single $X$-check mechanism $a$ (as equivalent events are merged per distinct $X$-check syndrome pattern), so combining its static prior $p_e$ with $m_{a\to e}$ gives the updated event probability $p^{\mathrm{opp}}_e=p_e m_{a\to e}/[(1-p_e)+p_e m_{a\to e}]$.
Each $Z$-check mechanism $a$ then combines these probabilities $p^{\mathrm{opp}}_e$ with its static unshared probability $p_{\rho_a}$ via Eq.~\eqref{eq:priors} to update its prior:
\begin{equation*}
p'_a=\frac{1}{2}\left[1-(1-2p_{\rho_a})\prod_{e\in S_a^{\mathrm{shared}}}\bigl(1-2p^{\mathrm{opp}}_e\bigr)\right],
\end{equation*}
yielding the prior log-likelihood ratio $\ell_a=\ln[(1-p'_a)/p'_a]$.

In the memory-BP schedule used by stage~(iii) and the final coupled search, each mechanism $a$'s effective prior is updated at every iteration as $(1-\gamma_a)\ell_a+\gamma_a\Lambda_a$.
Here $\Lambda_a$ holds mechanism $a$'s current total log-likelihood ratio, initialized on leg~1 to the graph's static prior log-likelihood ratio and carried from the end of each leg to the next; after each cross-basis exchange, $\ell_a$ is updated to the newly computed value $\ln[(1-p'_a)/p'_a]$ above.
A coupled leg stops and is declared converged as soon as the memory-basis hard decision satisfies all memory-basis detectors, even if the opposite basis has not converged.

\textit{Four-stage BP cascade.}
The four stages below use the BP budgets and convergence targets in Sec.~\ref{sm:stages-config}.
\begin{itemize}[leftmargin=1.4em,itemsep=2pt,topsep=2pt]
\item \emph{Stage~(i) --- Fast filter (layered BP):} runs layered BP directly on the $Z$-check decoding graph with the per-shot priors of Eq.~\eqref{eq:priors}, using sum-product updates initially and normalized min-sum afterwards. Once a shot's hard decision satisfies every detector, it exits immediately without Pauli-frame refinement.
\item \emph{Stage~(ii) --- Memory-BP ensemble:} each unconverged shot runs a sequential chain of BP-with-memory passes (``legs'') following Relay-BP~\cite{muller2025improved}. At every iteration, error mechanism $j$'s effective prior is $(1-\gamma_j)\ell_j+\gamma_j\Lambda_j$, where $\ell_j$ is its per-shot prior log-likelihood ratio from Eq.~\eqref{eq:priors} and $\Lambda_j$ holds its current total log-likelihood ratio (initialized to $\ell_j$ on leg~1 and carried over from one leg to the next). Every converged candidate is refined and priced by PFA. Shots reaching the convergence quorum finish here with the lowest-cost candidate. A shot below the quorum advances to stage~(iii) and keeps any refined candidate for comparison with later stages.
\item \emph{Stage~(iii) --- Coupled two-basis BP and coupled sweeps:} shots below the stage-(ii) quorum first run the coupled two-basis BP of Eq.~\eqref{eq:coupled} (\emph{Coupled tier}). If no leg converges, the shot also runs parallel coupled chains with randomly rescaled and perturbed prior log-likelihood ratios (\emph{Coupled sweeps}). All converged stage-(iii) candidates are refined and priced by PFA. Shots with at least one candidate finish here with the lowest-cost solution; shots with none advance to stage~(iv).
\item \emph{Stage~(iv) --- Retry ensemble and single-basis prior sweeps:} shots with no converged stage-(iii) candidate first run another single-basis memory-BP pass (reinitialized to the per-shot priors of Eq.~\eqref{eq:priors} with new random $\gamma_j$ draws). If this pass finds any converged candidates, they are refined and priced by PFA and the shot finishes here without entering the sweeps. Otherwise, the shot steps through three progressively larger tiers of single-basis memory-BP variants (\emph{Sweep tiers 1--3}), each using rescaled and perturbed prior log-likelihood ratios $\ell_j$. PFA refines all candidates from the first tier that yields any. Shots with no converged variant in any tier proceed to boundary completion and fallback below.
\end{itemize}

\textit{Boundary completion and fallback.}
If no leg converges by the end of stage~(iv), we take the hard decision with the fewest unsatisfied detectors from the stage-(iv) retry pass and project it onto its data-error set $D_0$.
By Lemma~\ref{lem:completion}, $(D_0,M(D_0))$ reproduces every intermediate detector, leaving only the final-boundary syndrome residual $r_Z=H_Z\bigl(z\oplus f_R(D_0)\bigr)\in\Ftwo^m$.
We solve $H_Z\Delta z=r_Z$ with ordered-statistics decoding (OSD) under multiple randomized weightings and apply the resulting flips $\Delta z$ at the final boundary to obtain valid candidates.
One standard BP+OSD-CS solution~\cite{roffe2020decoding,roffe2022ldpc} (retained if it satisfies all detectors) is added alongside these completed candidates.
Finally, if a shot's lowest-cost decision after PFA refinement comes from the stage-(iv) prior sweeps or boundary completion and fallback, we run a final coupled search with parallel two-basis chains (\emph{Stage-(iv) coupled chains}).

\subsection{Configuration and parameters}\label{sm:stages-config}

Table~\ref{tab:params} gives the BP and PFA search budgets used in the benchmarks.
The opposite-basis BP pass for Eq.~\eqref{eq:priors} and the stage-(i) filter use sum-product for the first five iterations and normalized min-sum thereafter.
For Mitten, the opposite-basis prior pass uses the $R-1$ detector layers formed by differences between successive noisy check outcomes.
BB likewise uses layers 2--12 of the opposite basis, although both boundary syndromes are available. Kasai uses all eight layers of its reduced detector graph.

PFA applies the two-state update of Lemma~\ref{lem:dp} separately in each sector, with cross-basis information entering the refinement cost through the per-shot priors.
In each pass, the shift search evaluates only dictionary operators $L$ for which at least half of the qubits in $\operatorname{supp}L$ are touched by data errors in $D$, running three coordinate-descent sweeps from each starting point.
We enumerated logical operators exhaustively through weight~14. The weight-13 cutoff retains 1,884 weight-12 logical operators per sector for BB \code{144,12,12} and permits only stabilizer shifts for Mitten \code{300,60,14}.
For Kasai \code{1152,580}, randomized search at weight~16 extends the dictionary to about $2.4\times10^5$ logical operators per sector with weights 12--16.

\begin{table}[htbp]
\caption{\textbf{BP and PFA search budgets for \dec{}.}
The BP limits apply to each decoded sector of a shot reaching the indicated stage. In the first two rows, the iteration limits are 10 for BB and Mitten and 30 for Kasai.
The prior pass supplies weights. Each converged leg in the subsequent BP passes contributes one candidate. In a stage-(iv) sweep tier, each variant runs one chain. After each parallel leg, the decoder retains all newly converged variants and stops the tier for that shot if at least four variants have converged in total.}
\label{tab:params}
\begin{ruledtabular}
\begin{tabular}{lcccc}
BP pass & Chains & Legs/chain & Iterations/leg & Candidate target/chain \\
\colrule
Opposite-basis prior pass & 1 & 1 & 10 / 30 & --- \\
(i) Fast filter & 1 & 1 & 10 / 30 & 1 \\
(ii) Memory-BP ensemble & 1 & 20 & 40 & 2 \\
(iii) Coupled tier & 1 & 20 & 40 & 2 \\
(iii) Coupled sweeps & 8 & 12 & 60 & 1 \\
(iv) Retry ensemble & 1 & 20 & 40 & 2 \\
(iv) Sweep tier 1 & 16 & 12 & 60 & 1 \\
(iv) Sweep tier 2 & 32 & 30 & 80 & 1 \\
(iv) Sweep tier 3 & 72 & 60 & 100 & 1 \\
Final coupled search & 8 & 8 & 60 & 2 \\
\colrule
\multicolumn{2}{l}{Boundary completion} & \multicolumn{3}{l}{8 starts per fallback shot} \\
\multicolumn{2}{l}{BP+OSD-CS fallback} & \multicolumn{3}{l}{Up to 100 BP iterations, OSD order~10} \\
\multicolumn{2}{l}{Each local PFA optimization} & \multicolumn{3}{l}{Up to 6 single-qubit sweeps, each with up to 8 hook passes} \\
\colrule
Shift search & Max.\ weight & Margin $\Delta_{\max}$ & Trial shifts/pass $K$ & Passes $N_{\mathrm{pass}}$ \\
\colrule
BB and Mitten & 13 & 40 & 8 & 6 \\
Kasai & 16 & 0 & 2 & 3 \\
\end{tabular}
\end{ruledtabular}
\end{table}

\section{Benchmark details}\label{sm:sweeps}

\subsection{Bivariate bicycle \code{144,12,12}}\label{sm:bb144}

\textit{Circuit and noise.}
We use the Gross \code{144,12,12} memory experiment of Bravyi \emph{et al.}~\cite{bravyi2024high}.
Its parity-check matrices $H_X, H_Z\in\Ftwo^{72\times 144}$ each have check weight~6 and qubit degree~3.
Starting with an ideal encoded Bell state between the 144 data qubits and 12 noiseless reference qubits, we simulate 12 noisy cycles in Stim~\cite{gidney2021stim} using the eight-step schedule (Table~5 in Ref.~\cite{bravyi2024high}), including the initial noisy $Z$-ancilla preparation before cycle~1, and obtain the final syndrome noiselessly.
Independently at each noisy location, each CNOT is followed by two-qubit depolarizing noise of strength $p$ (each of the 15 non-identity Paulis with probability $p/15$), each explicit idle by one-qubit depolarizing noise of strength $p$ ($X$, $Y$, $Z$ each with probability $p/3$), each ancilla preparation produces the orthogonal state with probability $p$ ($X$ error after $\ket{0}$ reset, $Z$ error after $\ket{+}$ reset), and each ancilla measurement outcome flips with probability $p$.
Both check families form 13 detector layers (including the initial and noiseless final boundaries), giving $13\times 144=1{,}872$ detectors.

\textit{Scoring.}
Final noiseless Bell-product measurements yield 12 logical $X$ and 12 logical $Z$ observables on the same shot. For Fig.~\ref{fig:benchmarks}(a), a mismatch in either or both sectors counts as one block failure.
The baseline scorer also counts declared failures and invalid recoveries, including corrections inconsistent with the joint syndrome.
For $K$ failures in $N$ shots the estimated block failure rate per cycle is $1-(1-K/N)^{1/12}$.
We apply the same transformation to the endpoints of the two-sided 95\% Clopper--Pearson interval for $K/N$.

Because this protocol uses ideal Bell-state preparation, a noiseless final syndrome, and joint failure across all 24 logical observables, it differs from single-basis \code{144,12,12} memory circuits (such as Ref.~\cite{pryadko2026distm4ri}), whose logical error rates are not directly comparable.

\textit{Decoder settings.}
\dec{} uses the budgets in Table~\ref{tab:params} and all 13 detector layers per sector, with layers 2--12 of the opposite sector informing its fault priors.

Relay-BP~\cite{muller2025improved} decodes the $X$ and $Z$ marginal graphs separately, and Relay-BP (joint) uses the joint detector error model.
Both use $\alpha=1$ and stop after five convergences per graph. The initial pass allows up to 80 iterations at $\gamma_0=0.125$, followed by up to 600 relay sets of at most 60 iterations each with memory strengths drawn uniformly from $[-0.24,0.66]$.
On the joint graph, PriorTilt~\cite{ye2026priortilt} allows 60 iterations for the initial BP pass and up to 6,000 rounds of six iterations. Its three-phase Gross schedule, tuned at $p=0.3\%$, switches after rounds 50 and 420.
Full-frame GARI-NMS~\cite{maan2025decoding} uses 24 ensemble members, at most 400 sweeps per member, and normalization $31/32$. Each sweep visits the auxiliary, $X$, and $Z$ checks in that order and tests all checks for convergence.

On each marginal graph, BP+OSD-CS7~\cite{roffe2020decoding,bravyi2024high} runs up to 10,000 parallel min-sum iterations with scaling $\alpha_t=1-2^{-t}$ and falls back to order-7 combination-sweep OSD.
BP+LSD-0~\cite{hillmann2024localized} uses the same BP schedule with a 30-iteration limit, fixed scaling $0.625$, and order-zero LSD on failure.
TEMPO-BP~\cite{you2026tempobp} applies the Gross $X$-memory settings to each sector, updating memory strengths every four iterations up to a 10,000-iteration limit.

\begin{table}[!htbp]
\caption{\textbf{Block failures / shots for Fig.~\ref{fig:benchmarks}(a).}
Each column gives the physical error probability $p$ in the 12-cycle Bravyi experiment. Counts include both sectors in every shot.}
\label{tab:bb-gross}
\begin{ruledtabular}
\begin{tabular}{lrrrrrr}
Decoder & 0.1\% & 0.2\% & 0.3\% & 0.4\% & 0.5\% & 0.6\% \\
\colrule
\dec{} & 39/3,740,000,000 & 132/70,300,000 & 132/2,520,000 & 115/131,000 & 940/131,000 & 5,765/131,000 \\
\colrule
Relay-BP & 30/72,061,891 & 30/618,846 & 30/36,667 & 30/3,196 & 30/380 & 30/83 \\
Relay-BP (joint) & 14/424,000,000 & 30/6,958,986 & 30/463,486 & 30/21,725 & 30/1,109 & 30/123 \\
PriorTilt & 30/373,336,508 & 30/6,004,279 & 30/227,921 & 30/24,244 & 30/3,937 & 30/601 \\
TEMPO-BP & 30/11,434,020 & 30/197,842 & 30/16,045 & 30/2,211 & 30/353 & 30/100 \\
BP+OSD-CS7 & 30/9,379,657 & 30/140,357 & 30/7,597 & 30/682 & 30/156 & 30/67 \\
BP+LSD-0 & 30/671,258 & 30/12,515 & 30/897 & 30/176 & 30/77 & 30/34 \\
GARI-NMS & 30/19,450 & 30/4,320 & 30/1,787 & 30/970 & 30/536 & 30/200 \\
\end{tabular}
\end{ruledtabular}
\end{table}

\FloatBarrier

\subsection{Mitten \code{300,60,14}}\label{sm:mitten}

\textit{Circuit and noise.}
Check matrices, logical bases, and hook-free extraction schedules for \code{300,60,14} are taken from the authors' release~\cite{bhardwaj2026high} (repository \texttt{a7b/yarn}, commit \texttt{1b58edd}).
Its parity-check matrices $H_X, H_Z\in\Ftwo^{120\times 300}$ each have check weight~9 and qubit degree~3 (240 qubits) or~6 (60 qubits).
We simulate separate single-basis $X$- and $Z$-memory experiments for $R=14$ cycles in Stim~\cite{gidney2021stim}, starting with noiseless preparation of all physical data qubits in $\ket{+}$ ($X$ memory) or $\ket{0}$ ($Z$ memory) and ending with direct data readout in the same basis.
One cycle prepares the $X$- and $Z$-check ancillas in $\ket{+}$ and $\ket{0}$, applies 12 CNOT layers for the $X$ checks (ancilla as control, data as target) and then 12 for the $Z$ checks (data as control, ancilla as target), and measures each ancilla in its preparation basis.
With 120 $X$ and 120 $Z$ checks, the detectors consist of the 120 memory-basis checks in cycle~1, all 240 checks XORed with their previous-cycle outcomes in cycles~$2\text{--}14$, and 120 final memory-basis checks comparing the final data-readout parities with cycle~14.
This yields $120 + 13\times 240 + 120 = 3{,}360$ detectors and 60 logical observables (each given by the parity of the final data readouts on one memory-basis logical operator).
Noise consists of two-qubit depolarizing noise of strength $p$ after every CNOT and single-qubit depolarizing noise of strength $p$ after every ancilla reset, before every ancilla measurement, and on every data qubit before the final readout (corresponding to an effective $2p/3$ flip probability per reset or measurement), with no idle noise.
The resulting detector error models contain 218,310 ($X$ memory) and 218,340 ($Z$ memory) error mechanisms.

\textit{Scoring.}
A shot with one or more incorrect logical predictions counts as one block failure.
For the three simulated decoders in Fig.~\ref{fig:benchmarks}(b) and Table~\ref{tab:sweep-mitten}, the rate per cycle is $1-[1-(P_X+P_Z)/2]^{1/14}$, where $P_X$ and $P_Z$ are the observed failure fractions in the two memory bases.
We compute two-sided 95\% Clopper--Pearson intervals from the pooled $X$ and $Z$ counts and transform both endpoints to per-cycle rates.

\textit{Telescoping and Relay-BP baselines.}
In the telescoping decoder~\cite{bhardwaj2026high}, S1 runs five sum-product iterations followed by five min-sum iterations on the memory-basis detector graph.
S2 and S3 use the GARI-transformed graph. S2 starts with 80 iterations ($\gamma_0=0.1$), followed by up to 40 relay passes of 60 iterations each. It accepts a shot only if the first three converged passes agree on the logical observables.
S3-A tries up to five BP variants with a limit of 100 iterations each. S3-B tries up to six prior settings, each with 80 initial iterations and up to 40 relay passes of 100 iterations. The first logical prediction to receive three votes across these passes is accepted.
S3-C takes the first converged result from 12 BP settings with limits of 200, 500, or 1,000 iterations per attempt and up to ten seeds per setting.
We disabled S4 and scored shots still unresolved after S3 against the all-zero logical prediction. The published S1--S4 results include the integer-programming fallback.

Following Leverrier~\cite{leverrier2026guidedfrontier}, we ran standalone Relay-BP~\cite{muller2025improved} on the memory-basis graph with unconditioned marginal priors.
It uses $\alpha=1$, up to 80 initial iterations at $\gamma_0=0.125$, and up to 300 relay sets of at most 60 iterations each. Subsequent memory strengths are drawn uniformly from $[-0.24,0.66]$, and decoding stops after five convergences.
We counted nonconvergence as a block failure.

\begin{table}[!htbp]
\caption{\textbf{Mitten \code{300,60,14} under circuit-level noise (Fig.~\ref{fig:benchmarks}(b)).}
The three simulated decoders use independent samples with equal numbers of shots per memory basis. Their intervals are two-sided 95\% Clopper--Pearson intervals.
$^*$The published S1--S4 rates and their 68.27\% Clopper--Pearson intervals were digitized from Fig.~2(a) of Ref.~\cite{bhardwaj2026high}.}
\label{tab:sweep-mitten}
\begin{ruledtabular}
\begin{tabular}{llrrrll}
Decoder & $p$ & Shots per basis & $X$ failures & $Z$ failures & Rate per cycle & Confidence interval \\
\colrule
\dec & 0.1\% & 40,000,000,000 & 4 & 1 & $4.46\times10^{-12}$ & $[1.45\times10^{-12},\,1.04\times10^{-11}]$ \\
 & 0.2\% & 450,000,000 & 6 & 4 & $7.94\times10^{-10}$ & $[3.81\times10^{-10},\,1.46\times10^{-9}]$ \\
 & 0.3\% & 6,000,000 & 25 & 22 & $2.80\times10^{-7}$ & $[2.06\times10^{-7},\,3.72\times10^{-7}]$ \\
 & 0.4\% & 50,000 & 28 & 23 & $3.64\times10^{-5}$ & $[2.71\times10^{-5},\,4.79\times10^{-5}]$ \\
\colrule
Telescoping S1--S3 & 0.1\% & 24,116,384 & 5 & 10 & $2.22\times10^{-8}$ & $[1.24\times10^{-8},\,3.66\times10^{-8}]$ \\
 & 0.2\% & 4,116,384 & 6 & 10 & $1.39\times10^{-7}$ & $[7.93\times10^{-8},\,2.25\times10^{-7}]$ \\
 & 0.3\% & 1,116,384 & 30 & 38 & $2.18\times10^{-6}$ & $[1.69\times10^{-6},\,2.76\times10^{-6}]$ \\
 & 0.4\% & 50,000 & 17 & 27 & $3.14\times10^{-5}$ & $[2.28\times10^{-5},\,4.22\times10^{-5}]$ \\
\colrule
Relay-BP & 0.1\% & 524,288 & 3 & 0 & $2.04\times10^{-7}$ & $[4.21\times10^{-8},\,5.97\times10^{-7}]$ \\
 & 0.2\% & 32,768 & 1 & 4 & $5.45\times10^{-6}$ & $[1.77\times10^{-6},\,1.27\times10^{-5}]$ \\
 & 0.3\% & 8,192 & 77 & 74 & $6.61\times10^{-4}$ & $[5.60\times10^{-4},\,7.75\times10^{-4}]$ \\
 & 0.4\% & 2,048 & 427 & 468 & $1.75\times10^{-2}$ & $[1.63\times10^{-2},\,1.86\times10^{-2}]$ \\
\colrule
Telescoping S1--S4$^*$ & 0.1\% & --- & --- & --- & $9.50\times10^{-12}$ & $[1.64\times10^{-12},\,3.13\times10^{-11}]$ \\
 & 0.2\% & --- & --- & --- & $3.07\times10^{-8}$ & $[2.84\times10^{-8},\,3.32\times10^{-8}]$ \\
\end{tabular}
\end{ruledtabular}
\end{table}

\FloatBarrier

\subsection{Kasai \code{1152,580}}\label{sm:kasai}

\textit{Code and noise.}
The \code{1152,580,\le12} affine-permutation CSS code~\cite{kasai2026breaking} is constructed from the coefficients in Table~A1 of Ref.~\cite{zhao2026towards} ($P=96$).
Its parity-check matrices $H_X, H_Z\in\Ftwo^{288\times 1152}$ each have check weight~12 and qubit degree~3.
Under the phenomenological noise model of Ref.~\cite{hu2026fast}, starting from an ideal encoded stabilizer state (known initial $X$- and $Z$-check parities), each of $R=8$ rounds applies single-qubit depolarizing noise of strength $p$ to every data qubit and measures all $X$ and $Z$ checks directly with outcome-flip probability $q=4p/3$, followed by a final noiseless measurement of all checks with no intervening data noise.
Since the eighth noisy measurement is immediately followed by the noiseless one, its outcome is redundant and omitted before decoding, leaving eight detector layers, eight data-error layers, and seven noisy measurement layers per sector.
Consequently, the decoding graph of each sector has $8\times 288=2{,}304$ detectors and $8\times 1{,}152+7\times 288=11{,}232$ error mechanisms.

\textit{Scoring.}
For \dec{}, both sectors share a depolarizing history, so $Y$ errors correlate their outcomes. Standalone Relay-BP and BP+LSD-CS10 sample the two memory bases independently and decode each with its full Stim detector error model.
One or more incorrect logical predictions count as one failure in that sector. The two baselines also count unresolved syndromes as failures, except in the $p=2\%$ BP+LSD-CS10 run.
With $P_X$ and $P_Z$ the sector failure probabilities and $\bar P=(P_X+P_Z)/2$, the rate per logical qubit per round in Fig.~\ref{fig:benchmarks}(c) is $[1-(1-\bar P)^{1/8}]/580$.
For these three decoders we pool the sector counts and apply the same transformation to both endpoints of the two-sided 95\% Clopper--Pearson interval.

\textit{Relay-BP and BP+LSD-CS10.}
Relay-BP~\cite{muller2025improved} uses up to 100 initial iterations at $\gamma_0=0.1$, followed by up to 300 relay sets of at most 60 iterations each with memory strengths drawn uniformly from $[-0.24,0.66]$.
It uses min-sum scaling $\alpha=1$, clips log-likelihood ratios at $\pm30$, and stops at the first syndrome-consistent correction.
BP+LSD-CS10~\cite{hillmann2024localized} runs up to 200 serial min-sum iterations with $\alpha_t=1-2^{-t}$ and invokes order-10 combination-sweep LSD if BP fails to converge.
Table~\ref{tab:sweep-kasai} lists the per-basis shot and failure counts archived in the code repository for both CPU curves, including the BP+LSD-CS10 rerun at $p=1.5\%$.

\textit{Published baselines.}
For neural triage, Tiered, and beam search, we use the rates and 95\% intervals of Hu \emph{et al.}~\cite{hu2026fast}, taking the neural triage and Tiered values at $p=1.5\%$ from their Table~I and digitizing the remaining points and error bars from their Fig.~3(b).

\begin{table}[!htbp]
\caption{\textbf{Kasai \code{1152,580} under phenomenological noise (Fig.~\ref{fig:benchmarks}(c)).}
Each of the $N$ \dec{} shots tests both sectors. Relay-BP and BP+LSD-CS10 use $N$ independent shots in each memory basis.
Rates and intervals are per logical qubit per round.}
\label{tab:sweep-kasai}
\begin{ruledtabular}
\begin{tabular}{lrrrrll}
Decoder & $p$ & Shots $N$ & $X$ failures & $Z$ failures & Rate & 95\% interval \\
\colrule
\dec{} & 1.00\% & 1,360,000,000 & 22 & 28 & $3.96\times10^{-12}$ & $[2.94\times10^{-12},\,5.22\times10^{-12}]$ \\
 & 1.25\% & 295,000,000 & 19 & 32 & $1.86\times10^{-11}$ & $[1.39\times10^{-11},\,2.45\times10^{-11}]$ \\
 & 1.50\% & 52,000,000 & 20 & 30 & $1.04\times10^{-10}$ & $[7.69\times10^{-11},\,1.37\times10^{-10}]$ \\
 & 1.75\% & 10,000,000 & 27 & 23 & $5.39\times10^{-10}$ & $[4.00\times10^{-10},\,7.10\times10^{-10}]$ \\
 & 2.00\% & 2,000,000 & 27 & 24 & $2.75\times10^{-9}$ & $[2.05\times10^{-9},\,3.61\times10^{-9}]$ \\
\colrule
Relay-BP & 1.00\% & 2,500,000 & 4 & 0 & $1.72\times10^{-10}$ & $[4.70\times10^{-11},\,4.41\times10^{-10}]$ \\
 & 1.25\% & 500,000 & 3 & 1 & $8.62\times10^{-10}$ & $[2.35\times10^{-10},\,2.21\times10^{-9}]$ \\
 & 1.50\% & 500,000 & 6 & 5 & $2.37\times10^{-9}$ & $[1.18\times10^{-9},\,4.24\times10^{-9}]$ \\
 & 1.75\% & 200,000 & 18 & 23 & $2.21\times10^{-8}$ & $[1.59\times10^{-8},\,3.00\times10^{-8}]$ \\
 & 2.00\% & 10,000 & 23 & 24 & $5.07\times10^{-7}$ & $[3.73\times10^{-7},\,6.74\times10^{-7}]$ \\
\colrule
BP+LSD-CS10 & 1.00\% & 5,000 & 1 & 2 & $6.47\times10^{-8}$ & $[1.33\times10^{-8},\,1.89\times10^{-7}]$ \\
 & 1.25\% & 5,000 & 3 & 4 & $1.51\times10^{-7}$ & $[6.07\times10^{-8},\,3.11\times10^{-7}]$ \\
 & 1.50\% & 3,500 & 2 & 11 & $4.01\times10^{-7}$ & $[2.13\times10^{-7},\,6.85\times10^{-7}]$ \\
 & 1.75\% & 2,000 & 16 & 15 & $1.68\times10^{-6}$ & $[1.14\times10^{-6},\,2.38\times10^{-6}]$ \\
 & 2.00\% & 1,000 & 17 & 17 & $3.69\times10^{-6}$ & $[2.56\times10^{-6},\,5.16\times10^{-6}]$ \\
\end{tabular}
\end{ruledtabular}
\end{table}

\FloatBarrier

\section{Decoding time measurements}\label{sm:protocol}

We measured decoding times on a dedicated host with one NVIDIA RTX~5090~D~v2 GPU and an AMD Ryzen~9 9950X3D2 CPU.
Timing starts with detector outcomes in host memory and ends when the predicted observables return to host memory. It includes transfers and all decoding stages. Sampling, compilation, initialization, warm-up, and scoring fall outside this interval.
Table~\ref{tab:oneshot-timing} gives the mean one-shot latency of \dec{} on the GPU.
For BB at $p=0.1\%$, the seven CPU baselines (Table~\ref{tab:bb-cpu-timing}) processed the same 2,000 shots as \dec{} in the same order.
For batched S1--S3 (Table~\ref{tab:telescoping-timing}), S1 used 2,048 shots per batch, S2 used 512 to fit GPU memory, and S3 used 32 CPU workers.

\begin{table}[!htbp]
\caption{\textbf{One-shot decoding latency of \dec{} ($B=1$).}
Mitten pools equal numbers of $X$- and $Z$-memory shots. Each BB or Kasai call decodes both sectors of one shot and counts as a stage-(i) exit when both finish there.
For BB we report the median of three run means on the same 2,000 shots at each noise rate.}
\label{tab:oneshot-timing}
\begin{ruledtabular}
\begin{tabular}{lrrrr}
Code & $p$ (\%) & Shots & Mean latency (ms) & Stage~(i) exits (\%) \\
\colrule
BB \code{144,12,12} & 0.1 & 2,000 & 0.764 & 96.15 \\
 & 0.2 & 2,000 & 1.75 & 82.70 \\
 & 0.3 & 2,000 & 3.72 & 56.20 \\
 & 0.4 & 2,000 & 7.22 & 25.90 \\
 & 0.5 & 2,000 & 12.7 & 7.35 \\
 & 0.6 & 2,000 & 31.7 & 1.00 \\
\colrule
Mitten \code{300,60,14} & 0.1 & 2,000 & 1.56 & 96.35 \\
 & 0.2 & 2,000 & 3.60 & 82.35 \\
 & 0.3 & 2,000 & 9.48 & 53.95 \\
 & 0.4 & 2,000 & 30.6 & 15.65 \\
\colrule
Kasai \code{1152,580} & 1.0 & 10,000 & 0.569 & 99.93 \\
 & 1.25 & 10,000 & 0.630 & 99.79 \\
 & 1.5 & 10,000 & 0.733 & 99.43 \\
 & 1.75 & 10,000 & 0.955 & 98.62 \\
 & 2.0 & 10,000 & 1.52 & 96.73 \\
\end{tabular}
\end{ruledtabular}
\end{table}

\begin{table}[!htbp]
\caption{\textbf{Single-core CPU latency for BB \code{144,12,12} at $p=0.1\%$ ($B=1$).}
Each call decodes both sectors of a 12-cycle shot, either jointly or in sequence. We retained all 2,000 timings per decoder, including the four GARI-NMS failures.
The 95\% intervals use 50,000 bootstrap resamples of the shots. For Relay-BP, the ratio of mean latencies for joint and separate decoding is $18.3$ (95\% paired bootstrap interval $[17.9,\,18.7]$).}
\label{tab:bb-cpu-timing}
\begin{ruledtabular}
\begin{tabular}{llrr}
Decoder & Sector decoding & Mean latency (ms) & 95\% interval (ms) \\
\colrule
Relay-BP & Separate & 8.53 & $[8.41,\,8.66]$ \\
Relay-BP & Joint & 156.12 & $[153.25,\,158.99]$ \\
PriorTilt & Joint & 51.39 & $[50.44,\,52.36]$ \\
TEMPO-BP & Separate & 1.88 & $[1.84,\,1.91]$ \\
BP+OSD-CS7 & Separate & 4.34 & $[2.75,\,6.64]$ \\
BP+LSD-0 & Separate & 4.29 & $[4.17,\,4.40]$ \\
GARI-NMS & Joint & 529.01 & $[490.99,\,569.15]$ \\
\end{tabular}
\end{ruledtabular}
\end{table}

\begin{table}[!htbp]
\caption{\textbf{Batched telescoping S1--S3 on Mitten \code{300,60,14}.}
We divide total decoding wall time by the number of timed shots, pooling equal numbers from the $X$ and $Z$ memory bases.}
\label{tab:telescoping-timing}
\begin{ruledtabular}
\begin{tabular}{rrr}
$p$ (\%) & Timed shots & Amortized time (ms/shot) \\
\colrule
0.1 & 16,384 & 1.38 \\
0.2 & 16,384 & 16.9 \\
0.3 & 8,192 & 49.4 \\
0.4 & 4,096 & 164 \\
\end{tabular}
\end{ruledtabular}
\end{table}
\FloatBarrier

\section{Ablation studies and diagnostics}\label{sm:diagnostics}

\textit{Mitten \code{150,30,10} decision-rule ablation.}
To test every component of \pfa{} under circuit-level noise, we evaluate the frozen \dec{} configuration on Mitten \code{150,30,10} ($R=10$, $p=0.2\%$), using the same circuit construction and noise model as in Sec.~\ref{sm:mitten}.
At this distance, the weight-13 cutoff retains 60 weight-9 stabilizers plus 13,730 ($X$ memory) and 12,302 ($Z$ memory) logical operators of weights 10--13.
We collect a fixed, balanced sample of $2\times10^{6}$ $X$- and $2\times10^{6}$ $Z$-memory shots ($4\times10^{6}$ total).
Independent CPU replay verified syndromes, logical observables, and costs across all 6,002,599 recorded candidate checkpoints.

The first four decision rules in Table~\ref{tab:e2-mitten150} rank the identical candidate set, while the full decoder additionally includes the final coupled search.
Across eligible slots, local optimization reduced cost on 95.1\% of slots (760,441/799,263; mean 19.37~nats, median 16.07, 95th percentile 49.56, max 151.13), and shifts accepted 25,514 stabilizer moves and 156 logical-operator moves (99 weight-10, 3 weight-11, 39 weight-12, 15 weight-13; mean reduction 0.20~nats, max 51.96).
On the 190 decisions with competing raw logical classes (median raw gap 21.53~nats), the raw runner-up saved more than the gap during local optimization in 100 cases (52.6\%) and reversed the winning class in 32 cases.
By contrast, 19 of the 22 prediction changes introduced by shifts occurred on shots where all raw BP candidates belonged to a single logical class.

\begin{table}[!htbp]
\caption{\textbf{Mitten \code{150,30,10} decision-rule ablation at $p=0.2\%$ ($R=10$, $4\times10^{6}$ balanced shots).}
All five rules share identical shots and pre-search candidate sets (the full decoder adds only the final coupled search).
Equivalent per-cycle rates equal $1-(1-P)^{1/10}$.
The last column reports (repaired, introduced) and the unadjusted exact two-sided paired sign-test $p$-value relative to the preceding row. Across non-adjacent rows, first converged $\to$ full decoder gives $(110,2)$ ($p=2.44\times10^{-30}$), minimum raw cost $\to$ after shifts gives $(42,2)$ ($p=1.13\times10^{-10}$), and minimum raw cost $\to$ full decoder gives $(51,2)$ ($p=3.18\times10^{-13}$).}
\label{tab:e2-mitten150}
\begin{ruledtabular}
\begin{tabular}{lrrrll}
Decision rule & $X$ ($2\times10^{6}$) & $Z$ ($2\times10^{6}$) & $X+Z$ ($4\times10^{6}$) & Rate per cycle & vs.\ previous row \\
\colrule
First converged & 90 & 74 & 164 & $4.10\times10^{-6}$ & --- \\
Minimum raw cost & 53 & 52 & 105 & $2.63\times10^{-6}$ & $(72,\,13)$, $p=4.63\times10^{-11}$ \\
After local optimization & 38 & 40 & 78 & $1.95\times10^{-6}$ & $(27,\,0)$, $p=1.49\times10^{-8}$ \\
After shifts & 31 & 34 & 65 & $1.63\times10^{-6}$ & $(15,\,2)$, $p=2.35\times10^{-3}$ \\
Full decoder & 26 & 30 & 56 & $1.40\times10^{-6}$ & $(9,\,0)$, $p=3.91\times10^{-3}$ \\
\end{tabular}
\end{ruledtabular}
\end{table}

\FloatBarrier

\textit{Conditional comparison with warm-started integer programming.}
To assess how closely \dec{} approaches exact optimization on the 164 Mitten \code{150,30,10} shots ($90$~$X$, $74$~$Z$) where the first converged candidate fails, we ran warm-started HiGHS~1.16.1 (single-threaded, 300~s wall limit per shot, zero absolute and relative MIP gap targets) on the Pauli-frame MILP matching Eq.~\eqref{eq:sm-cost}.
The model assigns one binary variable to each merged data fault (9,600~$X$ and 9,750~$Z$ variables, including 3,450 and 3,600 hooks) and each of the 600 measurement faults, together with 660 nonnegative integer slack variables enforcing the parity constraints across the 11 memory detector layers with vanishing final mismatch.
Each shot was warm-started from the winning \dec{} configuration (lowering cost by 3.60--144.67~nats, median 43.03~nats, relative to the first converged candidate across the 110 \dec{}-repaired shots), supplying a valid upper bound without excluding any strictly cheaper solution in any logical class.

Table~\ref{tab:e3-mitten150-ip} summarizes the conditional recovery ladder on the 164 first-converged failures.
Across the 164 shots, warm-started HiGHS retained all 110 \dec{} recoveries (90 proved optimal, 20 timed out with the correct incumbent) and resolved 24 of the 54 shared failures (20 proved optimal, 4 timed out with a cheaper correct incumbent).
All 30 remaining wrong incumbents timed out (3 cheaper wrong, 27 no improvement).
Among the 110 \dec{}-repaired shots, 72 winners were already optimal, 18 yielded cheaper correct optima, 4 timed out with cheaper correct incumbents, and 16 timed out without improvement.
Outside the 164-shot set, HiGHS corrected one of the two \dec{} regressions from initially correct shots (cheaper correct optimum, saving 1.90~nats in 189.08~s) and timed out without improvement on the other (gap 4.86\%).

\begin{table}[!htbp]
\caption{\textbf{Conditional recovery on the 164 Mitten \code{150,30,10} first-converged failures ($p=0.2\%$, $R=10$).}
Every row evaluates the rule on the same 164 shots where the first converged BP candidate fails (90~$X$, 74~$Z$).
Outside failures count errors introduced on the 3,999,836 initially correct shots relative to first convergence; these shots were not run through HiGHS, so no population integer-programming rate is inferred.
For HiGHS (300~s per shot, warm-started from \dec{}), a timeout retains its best verified feasible incumbent (110 correct optima, 24 correct timeouts, and 30 wrong timeouts).}
\label{tab:e3-mitten150-ip}
\begin{ruledtabular}
\begin{tabular}{lrrrr}
Decision rule & Recovered / 164 & Wrong / 164 & Outside failures & All $4\times10^{6}$ failures \\
\colrule
First converged & 0 (0.0\%) & 164 & 0 & 164 \\
Minimum raw cost & 72 (43.9\%) & 92 & 13 & 105 \\
After local optimization & 88 (53.7\%) & 76 & 2 & 78 \\
After shifts & 101 (61.6\%) & 63 & 2 & 65 \\
Full decoder (\dec{}) & 110 (67.1\%) & 54 & 2 & 56 \\
HiGHS, 300~s (conditional) & 134 (81.7\%) & 30 & Untested & --- \\
\end{tabular}
\end{ruledtabular}
\end{table}

\FloatBarrier

\end{document}